\documentclass[prb,twocolumn,superscriptaddress,aps,longbibliography,nofootinbib]{revtex4-2}
\usepackage{graphicx}
\usepackage{csquotes}

\usepackage[colorinlistoftodos,prependcaption]{todonotes}
\usepackage{amsmath}
\usepackage{braket}
\usepackage{amsfonts}
\usepackage{tabularx}

\usepackage[breaklinks=true,colorlinks,citecolor=blue,linkcolor=blue,urlcolor=blue]{hyperref}

\newcommand\startsupplement{%
       \newpage\clearpage
       \setcounter{secnumdepth}{2}
       \setcounter{table}{0}
       \renewcommand{\thetable}{S\arabic{table}}
       \setcounter{figure}{0}
       \renewcommand{\thefigure}{S\arabic{figure}}
       \setcounter{equation}{0}
       \renewcommand{\theequation}{S\arabic{equation}}
       \setcounter{section}{0}
       \renewcommand{\thesection}{Sec.~\Roman{section}}
       \renewcommand{\thesubsection}{Sec. \Roman{section}. \Alph{subsection}}
    }

\date{\today}

\begin{document}

\title{Competing phases in a quadratic spin-Holstein model}

\author{Yi-Fan Qu}
\affiliation{Institute for Theoretical Physics, ETH Z\"urich, 8093 Zurich, Switzerland}
\affiliation{CAS Key Laboratory of Theoretical Physics, Institute of Theoretical Physics, Chinese Academy of Sciences, Beijing 100190, China}

\author{Johannes Knörzer}
\email{jknoerzer@ethz.ch}
\affiliation{Department of Physics, ETH Zürich, 8093 Z\"urich, Switzerland}
\affiliation{Institute for Theoretical Studies, ETH Z\"urich, 8006 Zurich, Switzerland}

\author{Tao Shi} 
\affiliation{CAS Key Laboratory of Theoretical Physics, Institute of Theoretical Physics, Chinese Academy of Sciences, Beijing 100190, China}
\affiliation{School of Physical Sciences, University of Chinese Academy of Sciences, Beijing 100049, China}
\author{Eugene Demler}
\affiliation{Institute for Theoretical Physics, ETH Z\"urich, 8093 Zurich, Switzerland}

\begin{abstract}
Quadratic electron-phonon interactions have recently been shown to substantially influence electronic phenomena, including polaron formation, bipolaron binding, and light-induced superconductivity.
Motivated by advances in experimental quantum simulation, we study a quadratic spin-Holstein model that may be realized with one-dimensional chains of trapped ions and that is related through a Jordan-Wigner transformation to spinless fermions with quadratic electron-phonon interaction.
Using a variational non-Gaussian state ansatz, we access strongly correlated regimes and map out the ground-state phase diagram at half filling, identifying charge density wave (CDW), phase separation (PS), and bond order wave (BOW) phases.
The uniform superconducting branch is metastable both at and away from half filling within the regimes studied.
Simulations with open boundary conditions, relevant for experimental implementations, reveal strong edge depletion and bulk states with coexisting CDW and BOW signatures.
Our results underscore the computational challenges of simulating such non-linearly interacting systems, particularly at strong coupling where competing orders and correlated phases emerge, and position trapped ions as a promising platform for exploring fermion-boson physics beyond linear interactions.
\end{abstract}

\maketitle

\section{Introduction}

Understanding the interplay between electrons and lattice vibrations is fundamental to condensed-matter physics, underpinning key phenomena such as superconductivity~\cite{cooper1956bound,bardeen1973electronphonon}, charge density waves~\cite{gruner1988dynamics}, and polaron formation~\cite{franchini2021polarons}.
Theoretical descriptions of electron-phonon interactions often rely on effective Hamiltonians, most notably the Fröhlich~\cite{frohlich1954electrons} and Holstein~\cite{holstein1959studies} models.
Although much of the theoretical progress to date has focused on these models with linear electron-phonon coupling, real materials can exhibit more intricate, non-linear interactions~\cite{dee2020relative,sous2021phononinduced}.
In particular, quadratic couplings cause qualitative modifications to a variety of physical phenomena, including the emergence of polarons~\cite{adolphs2013going,ragni2023polaron}, bipolaron superconductivity~\cite{han2024quantum}, or soliton states~\cite{zhang2023soliton}.
Light-induced quadratic electron-phonon interactions have also been identified as a cause for changes in electronic properties, including superconductivity~\cite{kennes2017transient}.

Quantitative studies of quadratic electron-phonon coupling usually require advanced numerical tools and are still relatively scarce.
Quantum simulation provides a powerful alternative route for studying such complex interactions by emulating condensed-matter models in controllable synthetic platforms~\cite{georgescu2014quantum,altman2021quantum}.
Trapped-ion systems have emerged as a particularly versatile platform in this context~\cite{blatt2012quantum,foss-feig2025progress}, enabling the simulation of various spin models and their couplings to bosonic degrees of freedom~\cite{so2024trappedion,so2025quantum,pagano2025fundamentals,marijanovic2026programmable}.
In linear spin-phonon models, laser-induced interactions between the ions' internal spin states and their collective vibrational modes are used to realize a broad class of effective Hamiltonians~\cite{porras2004effective,friedenauer2008simulating,jurcevic2014quasiparticle,richerme2014nonlocal,zhang2017observation}.
Among these are Holstein-type models, where the displacement of an ion around its equilibrium position is linearly coupled to its spin degree of freedom, with long-range hopping terms between distant spins~\cite{mezzacapo2012digital,stojanovic2012quantum,knorzer2022spinholstein}.
Recently, several studies have investigated quadratic spin-phonon couplings, where the spin couples to the square of the ion displacement~\cite{mazzanti2021trapped,katz2022body,katz2023demonstration,gallagher2025quadratic,nagies2025role}.
While the realization of strong quadratic couplings remains experimentally demanding, several proposals outline feasible pathways for implementing such interactions in trapped-ion setups.
The ground-state phase diagram  and competing orders in these models, however, remain largely unexplored.

\begin{figure}[b]
\centering
\includegraphics[width=0.97\linewidth]{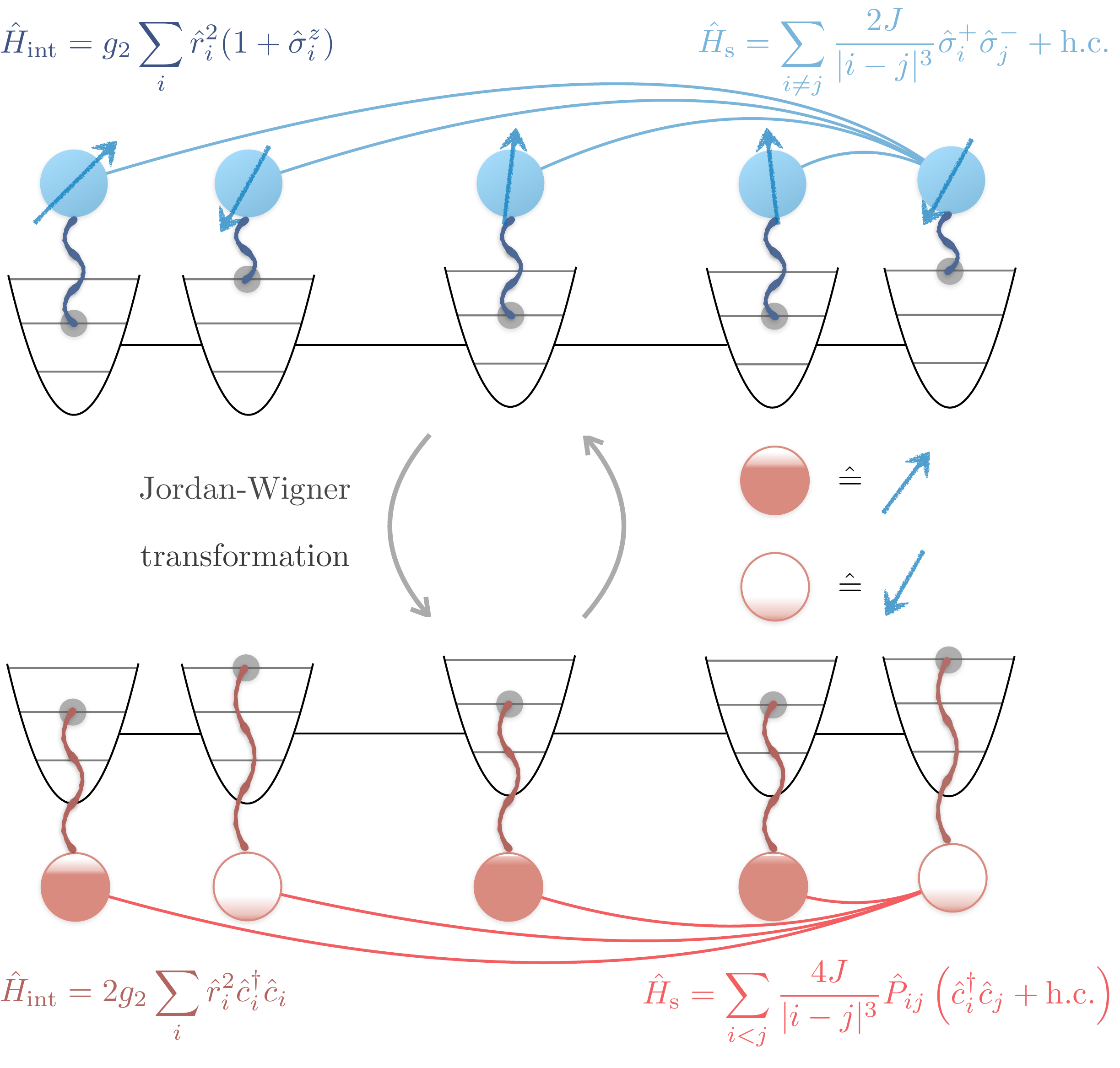}
\caption{Schematic depiction of effective model.
\emph{Upper panel:} Spin-phonon model, where spins ($1+\hat \sigma_i^z$) are locally coupled to squared displacements ($\hat r_i^2$), with long-range interactions between distant spins ($\hat \sigma_i^+ \hat \sigma_j^-$).
Through a Jordan-Wigner transformation, this is mapped onto a fermionic problem depicted in the \emph{lower panel}:
fermionic occupations ($\hat n_i = \hat c_i^\dagger \hat c_i$) are coupled quadratically to local phonons ($\hat r_i^2$), with long-range hopping between fermionic sites ($\hat c_i^\dagger \hat c_j$).
}
\label{fig:schematic}
\end{figure}

In this work, we investigate a quadratic spin-Holstein model motivated by trapped-ion systems.
By mapping the spin degrees of freedom to spinless fermions, we obtain a quadratic Holstein-like model, characterized by a local coupling between the fermionic density and the square of phonon displacement.
Using a combination of variational non-Gaussian states (NGS)~\cite{shi2018variational} and density matrix renormalization group (DMRG)~\cite{white1992density}, we analyze the low-energy physics and interplay between phonon dispersion and non-linear interactions.

This paper is structured as follows.
In Sec.~\ref{sec: model} we introduce the quadratic spin-Holstein model and relate its spin and fermionic representations through a Jordan-Wigner transformation, which we employ in our numerical simulations based on matrix-product state and variational non-Gaussian state representations, respectively.
Sec.~\ref{sec:phases} presents our numerical results at half filling and ground-state phase diagram under periodic boundary conditions, together with a solvable two-site model that provides physical intuition.
Results obtained under open boundary conditions, which are relevant for trapped-ion experiments, are discussed in Sec.~\ref{sec:open-boundary-conditions}.
We summarize our findings in Sec.~\ref{sec:outlook}, discuss the metastable SC branch and its competing ground states at and away from half filling, and outline future directions.

\section{Setup and Model} \label{sec: model}

We consider a one-dimensional chain of $L$ ions that is governed by the effective model
\begin{equation}\label{eq:full-model}
        \hat{H} = \hat{H}_{\rm s}+\hat{H}_{\rm ph}+\hat{H}_{\rm int},
\end{equation}
with a spin contribution ($\hat{H}_{\rm s}$), a phonon part ($\hat{H}_{\rm ph}$) and a spin-phonon interaction ($\hat{H}_{\rm int}$).
As we specify below, this model equivalently describes effective spin-$1/2$ particles or fermions, respectively, that are coupled to lattice vibrations, as is schematically depicted in Fig.~\ref{fig:schematic}.

The spin contribution is parameterized by a coupling strength $J$ and reads
\begin{equation}\label{eq:spin-interaction}
     \hat{H}_{\rm s} = \sum _{i \neq j} \frac{2J}{\left|i-j|^3\right.}\hat{\sigma} _i^{+} \hat{\sigma }_j^{-} + \mathrm{h.c.}
\end{equation}
With trapped ions, these spin-spin interactions are typically mediated by transverse phonon modes and are controlled by externally applied optical electric fields~\cite{monroe2021programmable}.

The motion along the chain is captured by
\begin{equation}\label{eq:phonon-model}
    H_{\rm ph} = \frac{\omega_z}{2}\left(\sum_i \hat{p}_i^2 + \sum _{i j} K_{i j} \hat{r}_i \hat{r}_j\right) ,
\end{equation}
where $\hat r_i$ and $\hat p_i$ denote the dimensionless position and momentum operators of the $i$th ion along the principal axis of the ion chain, respectively.
The trap frequency $\omega_z$ determines the confinement of each ion and the matrix elements of $K$ are given by~\cite{james1998quantum}
\begin{equation} \label{eq: K matrix}
    K_{i j}=\left(1 + \sum_{l\neq i} \frac{2\beta}{\left|i-l|^3\right.}\right)\delta_{i j}-\frac{2\beta}{\left|i-j|^3\right.}(1-\delta _{i j}),
\end{equation}
where $\delta$ denotes the Kronecker delta and $\beta$ is positive and represents the ion trap stiffness.
Larger (smaller) values of $\beta$ correspond to stronger (weaker) phonon dispersion.
In a trapped-ion setup, $\beta$ quantifies the ratio of Coulomb interaction energy between two adjacent ions to the confinement energy set by the ion trap.

Finally, we consider a spin-phonon coupling along the $\hat z$ direction that is quadratic in the ions' displacement,
with interaction Hamiltonian
\begin{equation}\label{eq:sp-interaction}
    \hat{H}_{\rm int} =2 g_2 \sum_i \hat{r}_i^2 \left(\hat{\sigma} _i^z+1\right),
\end{equation}
where $g_2$ is the on-site coupling strength.
When $g_2< -\omega_z/4$, the system becomes unstable as the model Hamiltonian \eqref{eq:full-model} is unbounded from below.

The realization of the considered model with trapped ions, but with linear instead of quadratic interactions, has been proposed in several works in the context of analogue quantum simulation~\cite{mezzacapo2012digital,stojanovic2012quantum,knorzer2022spinholstein}.
Nonlinear interactions as required in \eqref{eq:sp-interaction} may be achieved using tightly focused optical tweezers~\cite{gallagher2025quadratic} or standing-wave laser fields~\cite{porras2004effective}.
By tuning the phase of these lasers, it is possible to engineer a spin-phonon interaction that is quadratic in the ion displacement, to leading order.
In this configuration, the interaction becomes quadratic in the Lamb-Dicke parameter, which is typically a small number, so the resulting coupling strength is suppressed relative to linear couplings.
In the following, we assume such nonlinear couplings and focus on understanding the physics and mapping out the ground-state phase diagram of the Hamiltonian~\eqref{eq:full-model}.

Through the Jordan-Wigner transformation $\hat{\sigma}^z_i=2 \hat{c}_i^\dagger \hat{c}_i - 1,\,\hat{\sigma}^+_i=\hat{c}_i^\dagger\exp{(i \pi \sum_{j<i} \hat{c}_j^\dagger \hat{c}_j)}$,
the spin and interaction parts of Eq.~\eqref{eq:full-model} can be mapped to
\begin{align}
    \hat{H}_{\rm s} =& \sum _{i < j} \frac{4J}{\left|i-j|^3\right.}\hat{P}_{i j} \left(\hat{c}_i^{\dagger } \hat{c}_j+ {\rm h.c.}\right),\notag\\
    \hat{H}_{\rm int} =& 4 g_2 \sum_i \hat{r}_i^2 \hat{c}_i^{\dagger }\hat{c}_i,
    \label{eq: fermionic Hamiltonion}
\end{align}
with fermionic modes and local quadratic fermion-phonon interactions. 
Here, $\hat{c}_i$ ($\hat{c}_i^\dagger$) creates (annihilates) a fermion at site $i$, and 
$\hat{P}_{ij}=\exp(i \pi \sum_{m=i+1}^{j-1} \hat{c}_m^{\dagger } \hat{c}_m)$ denotes the string operator.
Throughout our numerical analysis with variational non-Gaussian states, we will use the fermionic description of the model without further specification.

\section{quantum phases of the quadratic Holstein model \label{sec:phases}}

We now analyze the ground state phases of the quadratic Holstein model~\eqref{eq:full-model} on an $L$-site chain with periodic boundary conditions (PBC).
To achieve this, we develop a variational ansatz employing non-Gaussian states of the form
\begin{equation} \label{eq: NGS ansatz}
    |\Psi _{\rm NGS}\rangle =  \hat{U}_S \hat{U}_{\rm GS}  \ket{0}
\end{equation}
with unitary operators
\begin{align} \label{eq: unitary operators}
    \hat{U}_{\rm GS} &= e^{-\frac{i}{2}  \hat{R}^T \xi_R \hat{R}} e^{\frac{i}{2} i \hat{C}^{\dagger } \xi_C  \hat{C}}, \notag \\
    \hat{U}_S &= e^{ -\frac{i}{2}  \sum _{i j}   \lambda _{i j} \left\{\hat{r}_i,\hat{p}_i\right\}  \hat{n}_j  }.
\end{align}
Here, $\ket{0}$ represents the vacuum state of the system.
The Gaussian operator $ \hat{U}_{\rm GS}$ is expressed as  an exponential of quadratic bosonic operators, $\hat{R}=(\hat{r}_1,\hat{r}_2,\dots,\hat{r}_L,\hat{p}_1,\hat{p}_2,\dots,\hat{p}_L )^T$, and fermionic operators, $\hat{C}=(\hat{c}_1,\hat{c}_2,\dots,\hat{c}_L,\hat{c}_1^\dagger,\hat{c}_2^\dagger,\dots,\hat{c}_L ^\dagger)^T$.
The Gaussian state, $  |\Psi _{\rm GS}\rangle =\hat{U}_{\rm GS}  \ket{0}$, is a product of a bosonic multi-mode squeezed state and a fermionic Slater determinant or BCS state, which contains no fermion-phonon entanglement.
The variational parameters within $\hat{U}_{\rm GS} $ are the $2L\times 2L$ matrices $\xi_R$ and $\xi_C$ \cite{shi2018variational}.

\begin{figure*}[!t]
    \centering
    \includegraphics[width=0.9\linewidth]{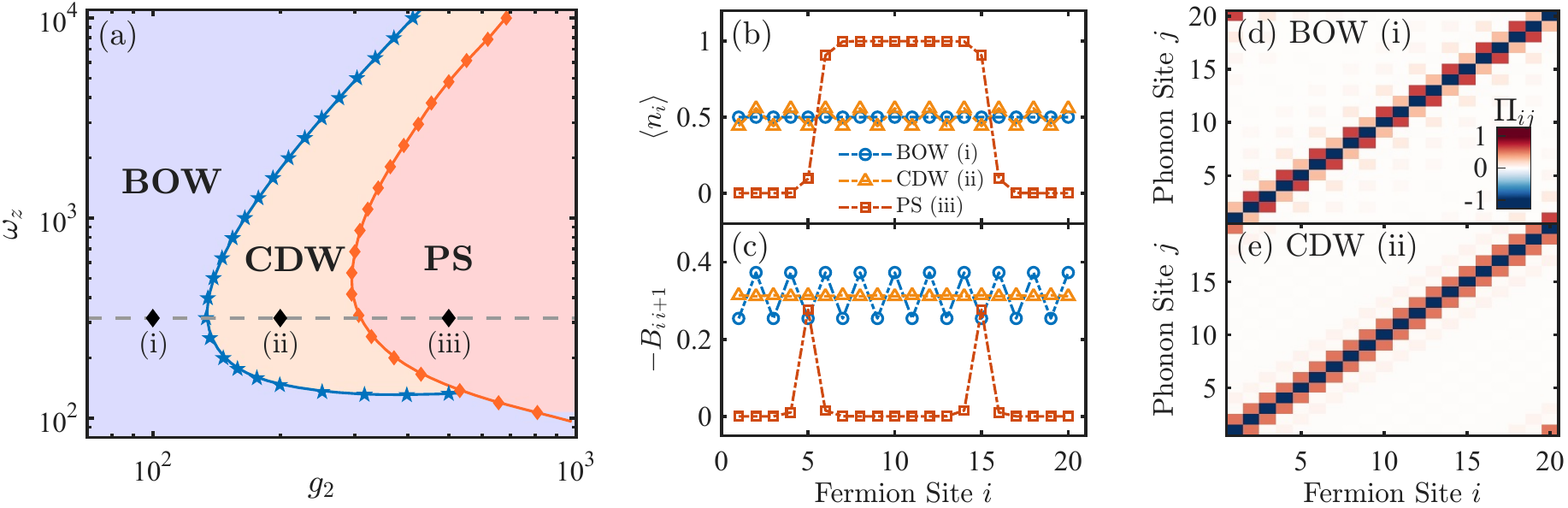}
    \caption{(a) Ground-state phase diagram of the quadratic Holstein model \eqref{eq:full-model} at half-filling, obtained using periodic boundary conditions (PBC).
    In the displayed parameter region, the system exhibits three distinct phases: bond order wave (BOW), charge density wave (CDW), and phase separation (PS).  The transition between the BOW and CDW phases is first-order. The dashed line corresponds to a fixed frequency $\log_{10}\omega_z =2.5$, with points $(\textrm{i})$, $(\textrm{ii})$, and $(\textrm{iii})$ marking representative states in the BOW, CDW, and PS phases, respectively. (b) Fermion density profile $\langle \hat{n}_i \rangle$ and (c) bond-order correlator $B_{i\,i+1}$ for the three representative points.
    (d), (e) Fermion-phonon correlation matrix $\Pi_{ij}$ for the the representative BOW point $(\textrm{i})$ and CDW point $(\textrm{ii})$.
    All calculations are performed using NGS ansatz, for a system with size $L=20$ and ion trap stiffness $\beta=1$.
    The hopping $J=1$ sets the energy unit.
    \label{fig: phase diagram} }
\end{figure*}

The non-Gaussian operator, $\hat{U}_S$, is responsible for generating fermion-phonon entanglement.
It implements density-dependent phonon squeezing, where the squeezing amplitude depends on the local fermion occupation number $\hat{n}_j$ at site $j$.
This choice is natural for the quadratic coupling considered here, since phonon parity is preserved and the fermion-conditioned lattice response appears as a change of phonon variance rather than as a finite displacement.
The variational matrix $\lambda_{i j}$ governs the strength and spatial profile of the entanglement, both local and nonlocal.
The non-Gaussian operator which we use here is fundamentally different from that previously used for linear Holstein models~\cite{shi2020variational,knorzer2022spinholstein}.
There, a Lang-Firsov transformation creates a density-dependent displacement of the phonon modes (\emph{i.e.}, a coherent state), rather than a squeezed state.

Through the imaginary-time evolution method \cite{shi2018variational}, the ground state is found by optimizing all variational parameters ($\xi_R$,  $\xi_C$ and $\lambda$) to minimize the energy expectation value.
Further details on the variational method and its numerical implementation are provided in Appendix \ref{appendix: NGS method}.

Using the NGS ansatz, we investigate  the phase diagram of the quadratic Holstein model \eqref{eq:full-model} at half filling on a periodic chain of $L=20$ sites. 
We characterize the phases using two primary observables: the local fermion density $\langle \hat{n}_i\rangle$ and the bond-order correlator, $B_{ij} = \langle \hat{c}^\dagger_i \hat{c}_j + \hat{c}^\dagger_j \hat{c}_i\rangle/2$ for $i\neq j$, where $\langle \dots\rangle$ denotes the expectation value in the variational ground state.
From these observables, we construct order parameters to distinguish the charge density wave (CDW) and bond order wave (BOW) phases.
The CDW order parameter,  \begin{equation}
    O_{\rm CDW}=\frac{1}{L}\sum_{i=1}^L (-1)^i \langle \hat{n}_i\rangle,
\end{equation}
measures staggered charge modulation. 
The BOW order parameter,
\begin{equation}
    O_{\rm BOW}=\frac{1}{L}\sum_{i=1}^L (-1)^i B_{i\,i+1},
\end{equation}
quantifies bond-strength dimerization via alternating nearest-neighbor correlations.

Numerically we find that the ground states of Eq.~\eqref{eq:full-model} exhibit three competing phases: BOW, CDW, and phase separation (PS).
Fixing $\beta=1$ and setting $J=1$ as the energy unit, Fig.~\ref{fig: phase diagram}(a) shows the obtained phase diagram as a function of the coupling strength $g_2$ and phonon frequency $\omega_z$.

Within the parameter window shown in Fig.~\ref{fig: phase diagram}(a), the BOW phase occupies the weaker-coupling region.
At a representative point in the phase diagram, $(\textrm{i})$ ($\log_{10} \omega_z=2.5$, $\log_{10} g_2=2$), the characterized BOW feature is a period-2 oscillation in the nearest-neighbor bond-order correlator $B_{i\,i+1}$, yielding $O_{\rm BOW}=0.038$ [Fig.~\ref{fig: phase diagram}(c)].
In contrast, the local density $\langle\hat{n}_i\rangle$ is uniform, with a vanishing CDW order parameter $O_{\rm CDW}\sim10^{-4}$.
The expansion of the BOW region toward the lower-frequency edge of Fig.~\ref{fig: phase diagram}(a) suggests that bond order may persist upon further reducing $\omega_z$.

Additional calculations beyond the displayed window show that the BOW phase extends over a broad region of parameter space, with $g_2\in[10^{-1},10^2]$ and $\omega_z\in [10^{1},10^4]$.
At smaller phonon frequencies, $\omega_z\lesssim10$, the BOW phase persists at weak coupling, while the CDW phase occupies the stronger-coupling region, roughly where $\omega_z\lesssim6$ and $g_2\gtrsim30\,\omega_z$.
At $g_2=0$, however, the spins decouple from the phonons and form a dipolar XY chain, whose low-energy physics at half filling is described by a Tomonaga-Luttinger liquid (TLL)~\cite{emperauger2025tomonaga}.
Determining  whether this TLL persists over a finite range of nonzero $g_2$ at fixed $\omega_z$ lies beyond the scope of this work.

Increasing the coupling strength drives a transition from the BOW to the CDW phase. 
At point ($\textrm{ii}$) ($\log_{10} \omega_z=2.5$, $\log_{10} g_2=2.3$), the roles of the order parameters are reversed: 
the local density  $\langle\hat{n}_i\rangle$ now oscillates with period $2$, with a comparatively large $O_{\rm CDW}=0.058$, while the bond correlations become nearly uniform ($O_{\rm BOW}\sim10^{-3}$).
Although both the BOW and the CDW phases break translational symmetry, they possess distinct spatial parities: the BOW state is symmetric about the bond centers, whereas the CDW state is symmetric about the site centers. 
The transition between these competing orders is first-order, marked by discontinuous jumps in both $O_{\rm BOW}$  and $O_{\rm CDW}$ at the phase boundary (see Appendix~\ref{appendix: first-order phase transitions}).

At strong coupling (large $g_2$), the system undergoes phase separation (PS).
At point $(\textrm{iii})$ ($\log_{10} \omega_z=2.5$, $\log_{10} g_2=2.7$),
fermions aggregate in one half of the system, leaving the other half empty [Fig.~\ref{fig: phase diagram}(b)].
These regions are separated by domain walls where the site has intermediate occupation ($0<\langle n_i \rangle <1$). 
Additionally, bond-order correlators are strictly confined to the domain walls [Fig.~\ref{fig: phase diagram}(c)].


To elucidate the microscopic mechanism driving these phases, we now examine the fermion-phonon correlation. 
Due to phonon parity symmetry ($\hat{P}_{\rm ph}: \hat{r}_i\rightarrow-\hat{r}_i$), expectation values linear in phonon displacement, such as $\langle \hat{r}_j\rangle$ and $\langle \hat{n}_i\hat{r}_j\rangle$, vanish.
Therefore, the leading non-vanishing correlation involves the quadratic phonon displacement, which we quantify with:
\begin{equation}
    \Pi_{i j}=\langle \hat{n}_i \hat{r}_j^2\rangle -\langle \hat{n}_i\rangle \langle \hat{r}_j^2\rangle.
\end{equation}
Fig.~\ref{fig: phase diagram}(d,e) shows  $\Pi_{i j}$ for the representative $(\textrm{i})$ BOW and $(\textrm{ii})$ CDW states, respectively.
In both phases,  the onsite correlation $\Pi_{i i}$ is uniformly negative, which lowers the interaction energy for $g_2>0$.
In the BOW state, $\Pi_{i\,i+1}$ oscillates with a period $2$, in phase with the bond-order modulations of $B_{i \,i+1} $.
This dimerization indicates Peierls instability \cite{peierls2001quantum}, arising from the  interplay between quadratic interaction and phonon dispersion.
In the CDW state, $\Pi_{ij}$ depends only on the distance $|i-j|$ and decays rapidly, indicating short-range correlations.
In contrast, the BOW state exhibits longer-range correlations with a slower decay of $\Pi_{i j}$ [cf. Figs.~\ref{fig: phase diagram}(d) and (e)].
In the PS state,  the correlations $\Pi_{ij}$ and $B_{ij}$ are, again, localized exclusively within the domain walls.

Finally, we note that the NGS approach can also access metastable superconducting (SC) states across different fermion fillings.
These states are obtained when the imaginary-time evolution is initialized with $U(1)$-symmetry-breaking trial states, such as product states of fermionic BCS states and the bosonic vacuum (see Appendix~\ref{appendix: metastable BCS state}).
Although absent from the ground-state phase diagram, they show the flexibility of our method in capturing competing orders.

We now examine the phase boundaries between BOW, CDW and PS within the parameter window presented in Fig.~\ref{fig: phase diagram}(a).
The reported phase transitions occur at relatively large phonon frequencies and coupling strengths, $\omega_z,g_2 \gtrsim 10^2$ (in units of $J$).
This behavior contrasts sharply with that of the linear Holstein model (for $\beta=1$), where transitions occur for parameters of order one, \emph{i.e.}, $\omega_z,g_1=O(1)$  \cite{knorzer2022spinholstein}.

In the high-frequency regime ($\log_{10}\omega_z \gtrsim 2.6$), the critical coupling $g_2$ separating the BOW and CDW phases [blue curve in Fig.~\ref{fig: phase diagram}(a)] increases monotonically with $\omega_z$.
In the low-frequency regime ($\log_{10}\omega_z < 2.6$), this boundary bends toward larger $g_2$ as $\omega_z$ decreases, becoming nearly horizontal for $2.3 \lesssim \log_{10} g_2 \lesssim 2.6$.
The phase boundary of the phase-separated regime forms an arc, with its minimum $g_2$ located at $\log_{10} \omega_z = 2.65$.
Consequently, the CDW region is confined to a narrow band of the phase diagram.
As discussed in Appendix~\ref{appendix: first-order phase transitions}, both the BOW–CDW and CDW–PS transitions are of first order.

To benchmark our NGS approach and independently confirm our numerical results, we performed complementary simulations using matrix product states (MPS)~\cite{cirac2021matrix} via the density matrix renormalization group (DMRG)~\cite{white1992density}.
At weak to intermediate coupling, the two methods yield excellent agreement in observables such as ground-state energies, densities, and correlations (see Appendix~\ref{appendix:dmrg-comparison}).
However, in the strong-coupling regime where large phonon occupations arise, the DMRG simulations become numerically challenging.
Even with local basis optimization~\cite{stolpp2020chargedensitywave}, the required local Hilbert space sizes grow rapidly, limiting the accessible parameter regime.
In contrast, the NGS ansatz remains tractable and captures the relevant physics deep in the strong-coupling regime, as can be seen from Fig.~\ref{fig: phase diagram}.

\begin{figure}[t!]
    \centering
    \includegraphics[width=0.99\linewidth]{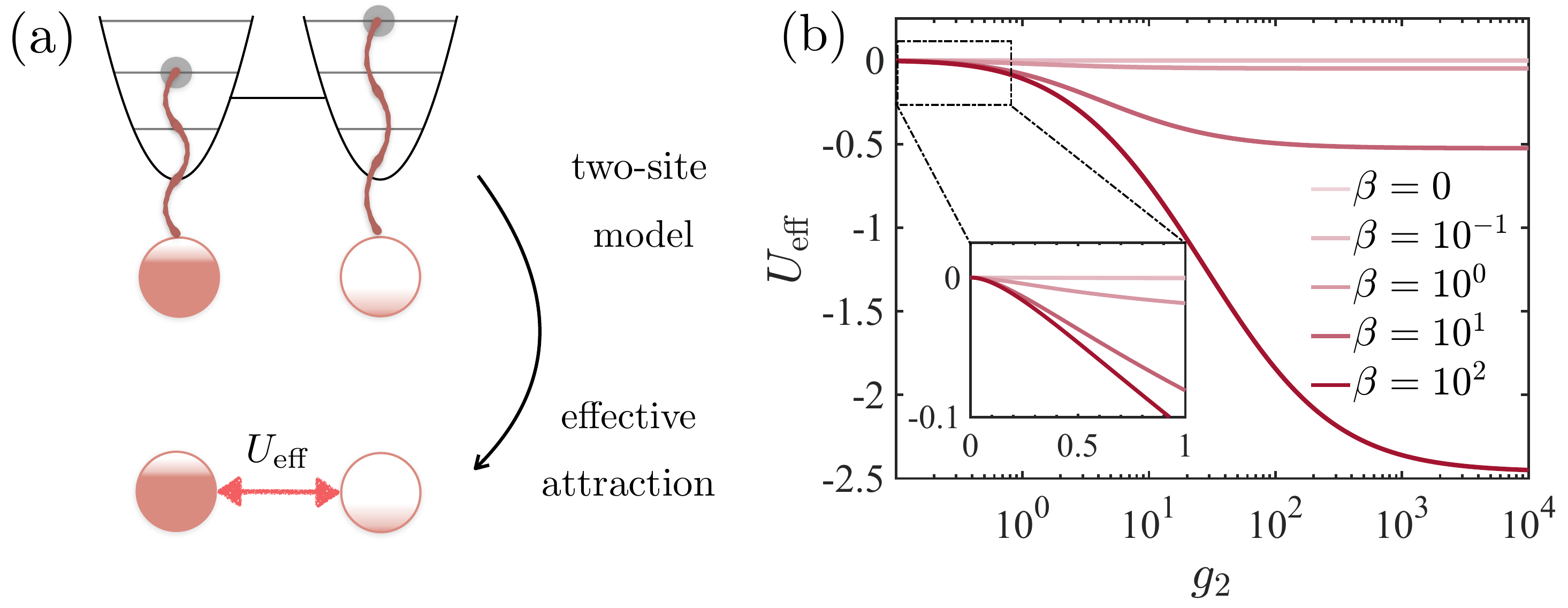}
\caption{
(a) Two-site model without spin-spin interaction and effective fermionic model with attractive interaction induced by phonons, as discussed at the end of Sec.~\ref{sec:phases}.
(b) Effective attraction strength $U_{\rm eff}$ of the two-site model as a function of spin-phonon coupling $g_2$, for different values of the ion trap stiffness $\beta$.}
\label{fig:two-site-model}
\end{figure}

\textit{Comparison with linear spin-Holstein model}.\textemdash
To build intuition for the differences from the linear model discussed above, we first analyze the quadratic Holstein model \eqref{eq:full-model} on a minimal two-site chain, as depicted in Fig.~\ref{fig:two-site-model}(a).
Setting $J=0$, this model becomes exactly solvable,
since the local fermion number operators ($\hat{n}_i \equiv \hat{c}_i^{\dagger } \hat{c}_i$) are conserved quantities and the Hamiltonian is block-diagonal in the fermion number basis.
Each block, corresponding to fixed occupations $(n_i = \braket{\hat n_i}$ for $ i=1,2)$, is a solvable quadratic bosonic Hamiltonian. The ground state energies $E_{N_{\rm tot}}$ for different blocks are determined by the total fermion numbers $N_{\rm tot}$ (details are provided in Appendix \ref{appendix: two-site models}).
These energies allow us to quantify the phonon-mediated interaction between fermions using an effective Hamiltonian, $\hat{H}_{\rm eff}=U_{\rm eff}\, \hat{n}_1 \hat{n}_2$. The effective interaction strength, $ U_{\rm eff}=E_{2}+E_{0}-2E_{1}$, is defined by the two-particle binding energy.

We find that phonon dispersion, together with the quadratic interactions, induces an effective attraction ($U_{\rm eff} < 0$) between the two fermions, as is schematically depicted in Fig.~\ref{fig:two-site-model}(a).
Setting the energy unit to $\omega_z=1$, Fig.~\ref{fig:two-site-model}(b) shows $U_{\rm eff}$ as a function of $g_2$ for various values of $\beta$.
We find that $U_{\rm eff}$ becomes zero when either $g_2=0$ or $\beta=0$.
In the former case of $g_2=0$, the interaction $\hat{H}_{\rm int}$ vanishes, eliminating the induced interaction.
In the latter case of $\beta=0$, sites $1$ and $2$ are disentangled, resulting in zero inter-site effective interaction. 
For $g_2,\beta>0$,  $U_{\rm eff}$ is always negative and decreases monotonically with increasing $g_2$ or $\beta$.
Moreover, the magnitude $|U_{\rm eff}|$ saturates to a finite value $\sqrt{1+\beta} - \frac{1}{2} - \frac{1}{2}\sqrt{1+2\beta}$ in the limit $g_2/\beta\rightarrow\infty$.

In contrast, the linear Holstein interaction $2g_1\sum_i\hat r_i\hat n_i$ induces an attraction of strength $|U_{\rm eff}'|=\frac{\beta}{1+2\beta}g_1^2$ (see Appendix~\ref{appendix: two-site models}).
Thus, the induced attraction grows quadratically with $g_1$, whereas it saturates at strong quadratic coupling for fixed $\beta$.
This saturation is similar to the behavior reported for quadratic polarons, whose properties remain largely insensitive to strong coupling \cite{ragni2023polaron}.
Although our analysis is restricted to a two-site model, we expect the underlying attractive mechanism and its distinct coupling dependence to persist in larger many-body systems.

\section{Results for open-boundary systems \label{sec:open-boundary-conditions}}

\begin{figure*}[ht!]
    \centering
    \includegraphics[width=0.9\linewidth]{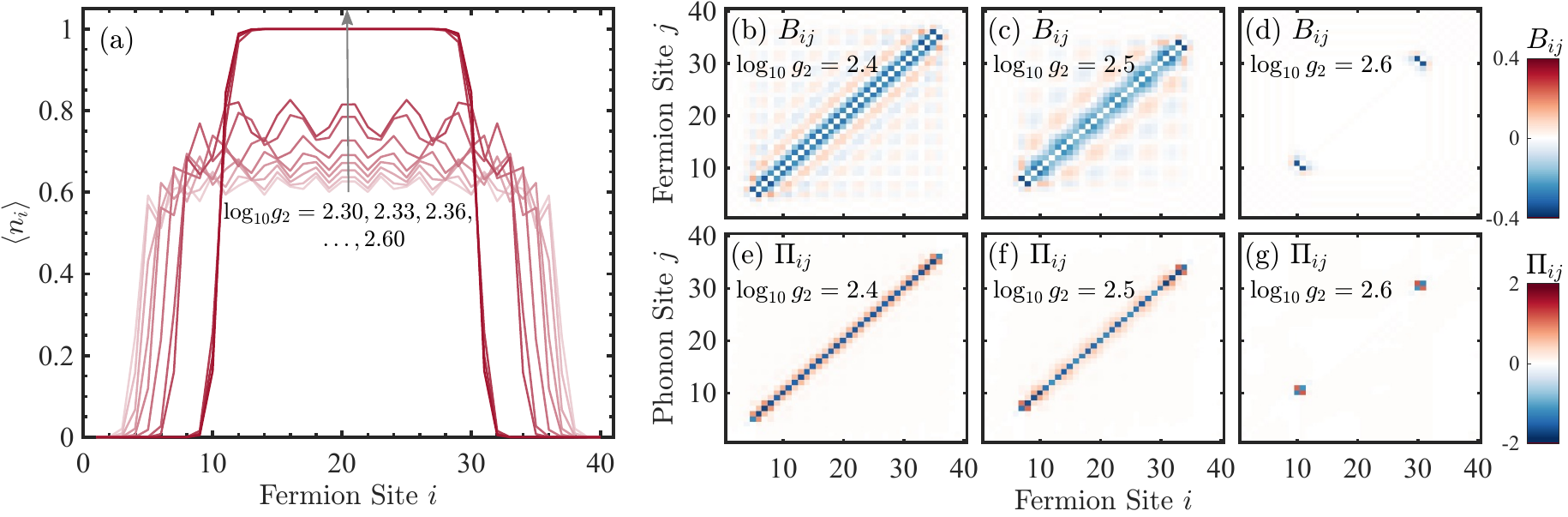}
\caption{
Ground-state properties at half filling, obtained using open boundary conditions (OBC).
(a) Fermion density profiles $\langle\hat{n}_i\rangle$ for different values of the coupling strength $g_2$,  calculated at a fixed frequency $\log_{10} \omega_z=2.5$. This corresponds to the path along the dashed line in the PBC phase diagram [Fig.~\ref{fig: phase diagram}(a)]. (b)-(d) Bond-order correlator $B_{ij}$ and (e)-(g) Fermion-phonon correlation matrices $\Pi_{ij}$ for $\log_{10} g_2=2.4$, $2.5$, and $2.6$.
All calculations are for a system of size $L=40$. Other parameters are the same as in Fig.~\ref{fig: phase diagram}: hopping $J=1$ (the energy unit) and stiffness $\beta=1$.
} \label{fig:OBC_result}
\end{figure*}

We now apply the NGS ansatz to investigate the quadratic Holstein model under open boundary conditions (OBC).
Our analysis focuses on a half-filled chain of $L=40$ sites, a system size accessible to current trapped-ion experiments~\cite{bruzewicz2019trappedion}. 
Figure~\ref{fig:OBC_result}(a) displays the fermion density profile, $\langle \hat{n}_i\rangle$, for fixed trap frequency $\log_{10} \omega_z=2.5$, stiffness $\beta=1$, and hopping amplitude $J=1$ (our energy unit).
These coupling strengths are chosen based on the PBC phase diagram [Fig.~\ref{fig: phase diagram}(a)], which shows high ground-state sensitivity near $\log_{10}g_2=2.4$.
Therefore, we focus on similar values for $g_2$ in the analysis of the OBC system.

Within the range $\log_{10} g_2\in [2.3,2.6]$, the system exhibits a pronounced edge effect, with fermion density suppressed to zero near the boundaries.
As $g_2$ increases, these zero-density regions expand, saturating at approximately half the system size for $\log_{10} g_2\gtrsim2.51$. 
Concurrently, the bulk filling exceeds $1/2$ and grows monotonically with $g_2$.
This behavior is attributed to an effective attractive interaction between fermions, 
the strength of which increases with $g_2$, as demonstrated by the two-site analysis in Sec.~\ref{sec: model}.

To investigate correlation features, we analyze the bond-order ($B_{ij}$) and fermion-phonon ($\Pi_{ij}$) correlaors, shown  in Fig.~\ref{fig:OBC_result} (b-d) and (e-g) for $\log_{10} g_2=2.4$, $2.5$, and $2.6$. 
The diagonal  elements $B_{ii}$ are set to zero.
The dominant values of both $B_{ij}$ and $\Pi_{ij}$ are localized near the diagonal ($i\approx j$), indicating that correlations are primarily short-ranged.
Consistent with the density profile, both correlators vanish in the regions of zero fermion occupation near the boundaries.

For $\log_{10} g_2 = 2.4$ and $2.5$, where the bulk filling is fractional, the correlators form distinct stripe patterns.
The bond-order correlator $B_{ij}$ also displays weaker correlations at larger separations, reflecting the long-range hopping in Hamiltonian~\eqref{eq: fermionic Hamiltonion}, whereas the fermion-phonon correlator $\Pi_{ij}$ is concentrated near the diagonal. The on-site correlations $\Pi_{ii}$ are negative, consistent with the positive fermion-phonon coupling $g_2$.
As $\log_{10}g_2$ increases from $2.4$ to $2.5$, the region supporting the stripe patterns contracts along the chain.
Spatial modulations are most evident in the nearest-neighbor bond-order correlator, $B_{i\,i+1}$, and the local fermion-phonon correlators, $\Pi_{ii}$.
Together with the density modulation, these features indicate coexisting CDW and BOW character in the bulk under OBC, in contrast to the PBC case, where the two orders occupy distinct regions of the phase diagram.

At $\log_{10} g_2 = 2.6$, the bulk reaches unit filling. Consequently, correlators within the bulk vanish, leaving non-zero values only at the domain walls separating the filled and empty regions. This state is characteristic of the PS phase, analogous to the PBC results.

In summary, under open boundary conditions, finite-size effects induce a structure with empty edges and a dense bulk. This bulk region undergoes a transition from a state with coexisting CDW/BOW correlations to a fully occupied PS state as $g_2$ increases.

\section{Conclusions and Outlook \label{sec:outlook}}

We have studied a quadratic Holstein-like model with nonlinear electron-phonon interactions.
Using a variational non-Gaussian state ansatz, we accessed strongly interacting regimes and resolved competing quantum phases across a broad range of couplings and phonon frequencies.
This approach allowed us to reliably access stronger couplings than are accessible in our DMRG simulations.

Our analysis shows that quadratic interactions induce an effective nonlocal attraction between fermions, as demonstrated in a solvable two-site model.
In larger systems comprising a few dozen sites at half filling, we identified BOW, CDW, and PS phases in the ground-state phase diagram.
The BOW phase, characterized by alternating bond correlations, has not been predicted in the context of the linear Holstein model.
Under open boundary conditions, which are realistic in most experimental implementations, we observed strong edge depletion and bulk regions with fractional fillings and coexisting CDW and BOW signatures, which evolve into PS states at stronger coupling.

Away from half filling, we find coexisting BOW and CDW order in the variational ground states within the parameter regimes studied (Appendix~\ref{appendix: metastable BCS state}).
An exception occurs at stronger coupling for $\nu=0.3$, where PS is favored.
The uniform SC branch is metastable and energetically disfavored relative to the competing ground states.

Quadratic electron-phonon interactions have recently been shown to significantly modify electronic properties in a range of contexts, including polaron formation, bipolaron binding, and light-induced superconductivity.
While our variational approach provides a powerful numerical framework for exploring these nonlinear effects, the simulations are computationally intensive, particularly in the strongly coupled regimes.
This highlights the value of experimental quantum simulation:
trapped-ion platforms may offer access to parameter regimes that are difficult to reach numerically, and enable controlled studies of nonlinear fermion-boson coupling.

A promising direction is to combine non-Gaussian transformations with more expressive numerical descriptions of the correlated electronic sector.
This has recently been explored by combining a Gaussian description of the phonons and exact diagonalization of the electronic degrees of freedom with a non-Gaussian transformation that captures electron-phonon correlations~\cite{wang2020zerotemperature}, as well as with matrix-product-state representations of the correlated electronic sector, enabling simulations of substantially larger systems~\cite{jiang2026scalable}.
Another approach is to represent non-Gaussian variational states as matrix-product states and use them as informed warm starts for subsequent DMRG calculations~\cite{mannstadt2026nongaussian}.

Future work could also investigate real-time dynamics, explore the interplay of linear and nonlinear couplings, and extend the approach to higher-dimensional systems.
Further studies of experimentally feasible setups could guide the realization of these models and enable controlled investigations of competing orders and nonequilibrium dynamics.

\section*{Acknowledgments}
We acknowledge useful discussions with Y. Wang, S. Chattopadhyay, M. H. Michael.
Y.Q. and E.D. acknowledge support by the SNSF project 200021\_212899, NCCR SPIN, a National Centre of Competence in Research, funded by the Swiss National Science Foundation (grant number 225153), the Swiss State Secretariat for Education, Research and Innovation (contract number UeM019-1).
E.D. also acknowledges support from the ARO grant number W911NF-20-1-0163.
J.K. gratefully acknowledges support from Dr. Max R\"{o}ssler, the Walter Haefner Foundation, and the ETH Z\"{u}rich Foundation.
Y.Q. and J.K. acknowledge the computational resources provided by the Swiss National Supercomputing Centre (CSCS) under project eth5.
T.S. acknowledges support from National Key Research and Development Program of China (Grant No.2017YFA0718304) and the NSFC (Grants No. 12525413 and No. 12135018).

\bibliography{ho-spin-phonon}

@article{adolphs2013going,
  title = {Going beyond the Linear Approximation in Describing Electron-Phonon Coupling: {{Relevance}} for the {{Holstein}} Model},
  shorttitle = {Going beyond the Linear Approximation in Describing Electron-Phonon Coupling},
  author = {Adolphs, C. P. J. and Berciu, M.},
  year = 2013,
  month = may,
  journal = {EPL (Europhysics Letters)},
  volume = {102},
  number = {4},
  pages = {47003},
  issn = {0295-5075, 1286-4854},
  doi = {10.1209/0295-5075/102/47003},
  urldate = {2025-06-23},
  copyright = {http://iopscience.iop.org/info/page/text-and-data-mining}
}

@article{altman2021quantum,
  title = {Quantum {{Simulators}}: {{Architectures}} and {{Opportunities}}},
  shorttitle = {Quantum {{Simulators}}},
  author = {Altman, Ehud and Brown, Kenneth R. and Carleo, Giuseppe and Carr, Lincoln D. and Demler, Eugene and Chin, Cheng and DeMarco, Brian and Economou, Sophia E. and Eriksson, Mark A. and Fu, Kai-Mei C. and Greiner, Markus and Hazzard, Kaden R.A. and Hulet, Randall G. and Koll{\'a}r, Alicia J. and Lev, Benjamin L. and Lukin, Mikhail D. and Ma, Ruichao and Mi, Xiao and Misra, Shashank and Monroe, Christopher and Murch, Kater and Nazario, Zaira and Ni, Kang-Kuen and Potter, Andrew C. and Roushan, Pedram and Saffman, Mark and {Schleier-Smith}, Monika and Siddiqi, Irfan and Simmonds, Raymond and Singh, Meenakshi and Spielman, I.B. and Temme, Kristan and Weiss, David S. and Vu{\v c}kovi{\'c}, Jelena and Vuleti{\'c}, Vladan and Ye, Jun and Zwierlein, Martin},
  year = 2021,
  month = feb,
  journal = {PRX Quantum},
  volume = {2},
  number = {1},
  pages = {017003},
  issn = {2691-3399},
  doi = {10.1103/PRXQuantum.2.017003},
  urldate = {2025-06-23},
  langid = {english}
}

@article{bardeen1973electronphonon,
  title = {Electron-{{Phonon Interactions}} and {{Superconductivity}}},
  author = {Bardeen, John},
  year = 1973,
  month = sep,
  journal = {Science},
  volume = {181},
  number = {4106},
  pages = {1209--1214},
  issn = {0036-8075, 1095-9203},
  doi = {10.1126/science.181.4106.1209},
  urldate = {2025-05-19},
  langid = {english}
}

@article{blatt2012quantum,
  title = {Quantum Simulations with Trapped Ions},
  author = {Blatt, R. and Roos, C. F.},
  year = 2012,
  month = apr,
  journal = {Nature Physics},
  volume = {8},
  number = {4},
  pages = {277--284},
  issn = {1745-2473, 1745-2481},
  doi = {10.1038/nphys2252},
  urldate = {2025-06-23},
  copyright = {http://www.springer.com/tdm},
  langid = {english}
}

@article{bruzewicz2019trappedion,
  title = {Trapped-Ion Quantum Computing: {{Progress}} and Challenges},
  shorttitle = {Trapped-Ion Quantum Computing},
  author = {Bruzewicz, Colin D. and Chiaverini, John and McConnell, Robert and Sage, Jeremy M.},
  year = 2019,
  month = jun,
  journal = {Applied Physics Reviews},
  volume = {6},
  number = {2},
  pages = {021314},
  issn = {1931-9401},
  doi = {10.1063/1.5088164},
  urldate = {2025-06-26},
  langid = {english}
}

@article{cirac2021matrix,
  title = {Matrix Product States and Projected Entangled Pair States: {{Concepts}}, Symmetries, Theorems},
  shorttitle = {Matrix Product States and Projected Entangled Pair States},
  author = {Cirac, J. Ignacio and {P{\'e}rez-Garc{\'i}a}, David and Schuch, Norbert and Verstraete, Frank},
  year = 2021,
  month = dec,
  journal = {Reviews of Modern Physics},
  volume = {93},
  number = {4},
  pages = {045003},
  issn = {0034-6861, 1539-0756},
  doi = {10.1103/RevModPhys.93.045003},
  urldate = {2024-07-04},
  langid = {english}
}

@article{cooper1956bound,
  title = {Bound {{Electron Pairs}} in a {{Degenerate Fermi Gas}}},
  author = {Cooper, Leon N.},
  year = 1956,
  month = nov,
  journal = {Physical Review},
  volume = {104},
  number = {4},
  pages = {1189--1190},
  issn = {0031-899X},
  doi = {10.1103/PhysRev.104.1189},
  urldate = {2025-05-19},
  copyright = {http://link.aps.org/licenses/aps-default-license},
  langid = {english}
}

@article{dee2020relative,
  title = {Relative Importance of Nonlinear Electron-Phonon Coupling and Vertex Corrections in the {{Holstein}} Model},
  author = {Dee, Philip M. and Coulter, Jennifer and Kleiner, Kevin G. and Johnston, Steven},
  year = 2020,
  month = aug,
  journal = {Communications Physics},
  volume = {3},
  number = {1},
  pages = {145},
  issn = {2399-3650},
  doi = {10.1038/s42005-020-00413-2},
  urldate = {2024-07-03},
  langid = {english}
}

@article{emperauger2025tomonaga,
  title = {Tomonaga-{{Luttinger Liquid Behavior}} in a {{Rydberg-Encoded Spin Chain}}},
  author = {Emperauger, Gabriel and Qiao, Mu and Chen, Cheng and Caleca, Filippo and Bocini, Saverio and Bintz, Marcus and Bornet, Guillaume and Martin, Romain and G{\'e}ly, Bastien and Klein, Lukas and Barredo, Daniel and Chatterjee, Shubhayu and Yao, Norman Y. and Mezzacapo, Fabio and Lahaye, Thierry and Roscilde, Tommaso and Browaeys, Antoine},
  year = 2025,
  month = jul,
  journal = {Physical Review X},
  volume = {15},
  number = {3},
  pages = {031021},
  issn = {2160-3308},
  doi = {10.1103/qfnp-6dpz},
  urldate = {2026-10-19},
  langid = {english}
}

@article{foss-feig2025progress,
  title = {Progress in {{Trapped-Ion Quantum Simulation}}},
  author = {{Foss-Feig}, Michael and Pagano, Guido and Potter, Andrew C. and Yao, Norman Y.},
  year = 2025,
  month = mar,
  journal = {Annual Review of Condensed Matter Physics},
  volume = {16},
  number = {1},
  pages = {145--172},
  issn = {1947-5454, 1947-5462},
  doi = {10.1146/annurev-conmatphys-032822-045619},
  urldate = {2025-06-23},
  copyright = {http://creativecommons.org/licenses/by/4.0/},
  langid = {english}
}

@article{franchini2021polarons,
  title = {Polarons in Materials},
  author = {Franchini, Cesare and Reticcioli, Michele and Setvin, Martin and Diebold, Ulrike},
  year = 2021,
  month = mar,
  journal = {Nature Reviews Materials},
  volume = {6},
  number = {7},
  pages = {560--586},
  issn = {2058-8437},
  doi = {10.1038/s41578-021-00289-w},
  urldate = {2025-05-19},
  langid = {english}
}

@article{friedenauer2008simulating,
  title = {Simulating a Quantum Magnet with Trapped Ions},
  author = {Friedenauer, A. and Schmitz, H. and Glueckert, J. T. and Porras, D. and Schaetz, T.},
  year = 2008,
  month = oct,
  journal = {Nature Physics},
  volume = {4},
  number = {10},
  pages = {757--761},
  issn = {1745-2473, 1745-2481},
  doi = {10.1038/nphys1032},
  urldate = {2025-05-09},
  langid = {english}
}

@article{frohlich1954electrons,
  title = {Electrons in Lattice Fields},
  author = {Fr{\"o}hlich, H.},
  year = 1954,
  month = jul,
  journal = {Advances in Physics},
  volume = {3},
  number = {11},
  pages = {325--361},
  issn = {0001-8732, 1460-6976},
  doi = {10.1080/00018735400101213},
  urldate = {2025-05-19},
  langid = {english}
}

@article{gallagher2025quadratic,
  title = {Quadratic Spin-Phonon Coupling and Bipolarons in Trapped Ions},
  author = {Gallagher, L. P. H. and Mazzanti, M. and Ackerman, Z. E. D. and Spreeuw, R. J. C. and {Safavi-Naini}, A. and Gerritsma, R.},
  year = 2025,
  journal = {arXiv:2502.04109 [quant-ph]},
  eprint = {2502.04109},
  primaryclass = {quant-ph},
  doi = {10.48550/arXiv.2502.04109},
  urldate = {2025-05-08},
  archiveprefix = {arXiv},
  copyright = {Creative Commons Attribution 4.0 International}
}

@article{georgescu2014quantum,
  title = {Quantum Simulation},
  author = {Georgescu, I. M. and Ashhab, S. and Nori, Franco},
  year = 2014,
  month = mar,
  journal = {Reviews of Modern Physics},
  volume = {86},
  number = {1},
  pages = {153--185},
  issn = {0034-6861, 1539-0756},
  doi = {10.1103/RevModPhys.86.153},
  urldate = {2025-06-23},
  copyright = {http://link.aps.org/licenses/aps-default-license},
  langid = {english}
}

@article{gruner1988dynamics,
  title = {The Dynamics of Charge-Density Waves},
  author = {Gr{\"u}ner, G.},
  year = 1988,
  month = oct,
  journal = {Reviews of Modern Physics},
  volume = {60},
  number = {4},
  pages = {1129--1181},
  issn = {0034-6861},
  doi = {10.1103/RevModPhys.60.1129},
  urldate = {2025-05-19},
  copyright = {http://link.aps.org/licenses/aps-default-license},
  langid = {english}
}

@article{han2024quantum,
  title = {Quantum {{Bipolaron Superconductivity}} from {{Quadratic Electron-Phonon Coupling}}},
  author = {Han, Zhaoyu and Kivelson, Steven A. and Volkov, Pavel A.},
  year = 2024,
  month = may,
  journal = {Physical Review Letters},
  volume = {132},
  number = {22},
  pages = {226001},
  issn = {0031-9007, 1079-7114},
  doi = {10.1103/PhysRevLett.132.226001},
  urldate = {2025-06-11},
  langid = {english}
}

@article{hauschild2024tensor,
  title = {Tensor Network {{Python}} ({{TeNPy}}) Version 1},
  author = {Hauschild, Johannes and Unfried, Jakob and Anand, Sajant and Andrews, Bartholomew and Bintz, Marcus and Borla, Umberto and Divic, Stefan and Drescher, Markus and Geiger, Jan and Hefel, Martin and H{\'e}mery, K{\'e}vin and Kadow, Wilhelm and Kemp, Jack and Kirchner, Nico and Liu, Vincent S. and Moller, Gunnar and Parker, Daniel and Rader, Michael and Romen, Anton and Scalet, Samuel and Schoonderwoerd, Leon and Schulz, Maximilian and Soejima, Tomohiro and Thoma, Philipp and Wu, Yantao and Zechmann, Philip and Zweng, Ludwig and Mong, Roger and Zaletel, Mike and Pollmann, Frank},
  year = 2024,
  month = nov,
  journal = {SciPost Physics Codebases},
  pages = {41},
  issn = {2949-804X},
  doi = {10.21468/SciPostPhysCodeb.41},
  urldate = {2025-08-18}
}

@article{holstein1959studies,
  title = {Studies of Polaron Motion},
  author = {Holstein, T},
  year = 1959,
  month = nov,
  journal = {Annals of Physics},
  volume = {8},
  number = {3},
  pages = {325--342},
  issn = {00034916},
  doi = {10.1016/0003-4916(59)90002-8},
  urldate = {2025-05-19},
  copyright = {https://www.elsevier.com/tdm/userlicense/1.0/},
  langid = {english}
}

@article{james1998quantum,
  title = {Quantum Dynamics of Cold Trapped Ions with Application to Quantum Computation},
  author = {James, D.F.V.},
  year = 1998,
  month = feb,
  journal = {Applied Physics B: Lasers and Optics},
  volume = {66},
  number = {2},
  pages = {181--190},
  issn = {0946-2171, 1432-0649},
  doi = {10.1007/s003400050373},
  urldate = {2025-06-25},
  copyright = {http://www.springer.com/tdm}
}

@misc{jiang2026scalable,
  title = {Scalable {{Simulation}} of {{Strongly Correlated Electron-Phonon Systems}} via {{Non-Gaussian Matrix Product States}}},
  author = {Jiang, Siyuan and Shi, Tao},
  year = 2026,
  month = jul,
  publisher = {arXiv},
  doi = {10.48550/ARXIV.2607.08176},
  urldate = {2026-10-19},
  copyright = {arXiv.org perpetual, non-exclusive license}
}

@article{jurcevic2014quasiparticle,
  title = {Quasiparticle Engineering and Entanglement Propagation in a Quantum Many-Body System},
  author = {Jurcevic, P. and Lanyon, B. P. and Hauke, P. and Hempel, C. and Zoller, P. and Blatt, R. and Roos, C. F.},
  year = 2014,
  month = jul,
  journal = {Nature},
  volume = {511},
  number = {7508},
  pages = {202--205},
  issn = {0028-0836, 1476-4687},
  doi = {10.1038/nature13461},
  urldate = {2025-05-09},
  langid = {english}
}

@article{katz2022body,
  title = {N -{{Body Interactions}} between {{Trapped Ion Qubits}} via {{Spin-Dependent Squeezing}}},
  author = {Katz, Or and Cetina, Marko and Monroe, Christopher},
  year = 2022,
  month = aug,
  journal = {Physical Review Letters},
  volume = {129},
  number = {6},
  pages = {063603},
  issn = {0031-9007, 1079-7114},
  doi = {10.1103/PhysRevLett.129.063603},
  urldate = {2025-05-09},
  langid = {english}
}

@article{katz2023demonstration,
  title = {Demonstration of Three- and Four-Body Interactions between Trapped-Ion Spins},
  author = {Katz, Or and Feng, Lei and Risinger, Andrew and Monroe, Christopher and Cetina, Marko},
  year = 2023,
  month = oct,
  journal = {Nature Physics},
  volume = {19},
  number = {10},
  pages = {1452--1458},
  issn = {1745-2473, 1745-2481},
  doi = {10.1038/s41567-023-02102-7},
  urldate = {2025-05-09},
  langid = {english}
}

@article{kennes2017transient,
  title = {Transient Superconductivity from Electronic Squeezing of Optically Pumped Phonons},
  author = {Kennes, Dante M. and Wilner, Eli Y. and Reichman, David R. and Millis, Andrew J.},
  year = 2017,
  month = may,
  journal = {Nature Physics},
  volume = {13},
  number = {5},
  pages = {479--483},
  publisher = {Nature Publishing Group},
  issn = {1745-2481},
  doi = {10.1038/nphys4024},
  urldate = {2022-09-06},
  copyright = {2017 Nature Publishing Group},
  langid = {english}
}

@article{knorzer2022spinholstein,
  title = {Spin-{{Holstein Models}} in {{Trapped-Ion Systems}}},
  author = {Kn{\"o}rzer, J. and Shi, T. and Demler, E. and Cirac, J. I.},
  year = 2022,
  month = mar,
  journal = {Physical Review Letters},
  volume = {128},
  number = {12},
  pages = {120404},
  issn = {0031-9007, 1079-7114},
  doi = {10.1103/PhysRevLett.128.120404},
  urldate = {2022-09-05},
  langid = {english}
}

@unpublished{mannstadt2026nongaussian,
  title = {Non-Gaussian Warm Starts for Density Matrix Renormalization Group, in Preparation},
  author = {Mannstadt, Jakob and Jonsson, Robert H. and Kn{\"o}rzer, Johannes},
  year = 2026
}

@misc{marijanovic2026programmable,
  title = {Programmable {{Polaron Models}} and {{Tomography}} in {{Trapped-Ion Quantum Simulators}}},
  author = {Marijanovic, Filip and Bhattacharya, Utso and Menon, Abhishek and So, Visal and Pagano, Guido and Demler, Eugene},
  year = 2026,
  month = oct,
  publisher = {arXiv},
  doi = {10.48550/ARXIV.2610.18970},
  urldate = {2026-10-19},
  copyright = {arXiv.org perpetual, non-exclusive license}
}

@article{mazzanti2021trapped,
  title = {Trapped {{Ion Quantum Computing Using Optical Tweezers}} and {{Electric Fields}}},
  author = {Mazzanti, M. and Sch{\"u}ssler, R. X. and Arias Espinoza, J. D. and Wu, Z. and Gerritsma, R. and {Safavi-Naini}, A.},
  year = 2021,
  month = dec,
  journal = {Physical Review Letters},
  volume = {127},
  number = {26},
  pages = {260502},
  issn = {0031-9007, 1079-7114},
  doi = {10.1103/PhysRevLett.127.260502},
  urldate = {2025-05-09},
  langid = {english}
}

@article{mezzacapo2012digital,
  title = {Digital {{Quantum Simulation}} of the {{Holstein Model}} in {{Trapped Ions}}},
  author = {Mezzacapo, A. and Casanova, J. and Lamata, L. and Solano, E.},
  year = 2012,
  month = nov,
  journal = {Physical Review Letters},
  volume = {109},
  number = {20},
  pages = {200501},
  issn = {0031-9007, 1079-7114},
  doi = {10.1103/PhysRevLett.109.200501},
  urldate = {2025-05-09},
  copyright = {http://link.aps.org/licenses/aps-default-license},
  langid = {english}
}

@article{monroe2021programmable,
  title = {Programmable Quantum Simulations of Spin Systems with Trapped Ions},
  author = {Monroe, C. and Campbell, W. C. and Duan, L.-M. and Gong, Z.-X. and Gorshkov, A. V. and Hess, P. W. and Islam, R. and Kim, K. and Linke, N. M. and Pagano, G. and Richerme, P. and Senko, C. and Yao, N. Y.},
  year = 2021,
  month = apr,
  journal = {Reviews of Modern Physics},
  volume = {93},
  number = {2},
  pages = {025001},
  issn = {0034-6861, 1539-0756},
  doi = {10.1103/RevModPhys.93.025001},
  urldate = {2025-06-23},
  langid = {english}
}

@article{nagies2025role,
  title = {The Role of Higher-Order Terms in Trapped-Ion Quantum Computing with Magnetic Gradient Induced Coupling},
  author = {Nagies, Sebastian and Geier, Kevin T and Akram, Javed and Okamoto, Junichi and Bantounas, Dimitrios and Wunderlich, Christof and Johanning, Michael and Hauke, Philipp},
  year = 2025,
  month = apr,
  journal = {Quantum Science and Technology},
  volume = {10},
  number = {2},
  pages = {025051},
  issn = {2058-9565},
  doi = {10.1088/2058-9565/adc1fe},
  urldate = {2025-06-12}
}

@misc{pagano2025fundamentals,
  title = {Fundamentals of {{Trapped Ions}} and {{Quantum Simulation}} of {{Chemical Dynamics}}},
  author = {Pagano, Guido and Adamczyk, Wojciech and So, Visal},
  year = 2025,
  publisher = {arXiv},
  doi = {10.48550/ARXIV.2505.20412},
  urldate = {2026-10-19},
  copyright = {Creative Commons Attribution Non Commercial No Derivatives 4.0 International}
}

@book{peierls2001quantum,
  title = {Quantum {{Theory}} of {{Solids}}},
  author = {Peierls, R. E.},
  year = 2001,
  month = feb,
  publisher = {Oxford University Press},
  doi = {10.1093/acprof:oso/9780198507819.001.0001},
  urldate = {2025-07-03},
  isbn = {978-0-19-850781-9}
}

@article{porras2004effective,
  title = {Effective {{Quantum Spin Systems}} with {{Trapped Ions}}},
  author = {Porras, D. and Cirac, J. I.},
  year = 2004,
  month = may,
  journal = {Physical Review Letters},
  volume = {92},
  number = {20},
  pages = {207901},
  issn = {0031-9007, 1079-7114},
  doi = {10.1103/PhysRevLett.92.207901},
  urldate = {2025-04-24},
  copyright = {http://link.aps.org/licenses/aps-default-license},
  langid = {english}
}

@article{ragni2023polaron,
  title = {Polaron with Quadratic Electron-Phonon Interaction},
  author = {Ragni, Stefano and Hahn, Thomas and Zhang, Zhongjin and Prokof'ev, Nikolay and Kuklov, Anatoly and Klimin, Serghei and Houtput, Matthew and Svistunov, Boris and Tempere, Jacques and Nagaosa, Naoto and Franchini, Cesare and Mishchenko, Andrey S.},
  year = 2023,
  month = mar,
  journal = {Physical Review B},
  volume = {107},
  number = {12},
  pages = {L121109},
  issn = {2469-9950, 2469-9969},
  doi = {10.1103/PhysRevB.107.L121109},
  urldate = {2025-06-12},
  langid = {english}
}

@article{richerme2014nonlocal,
  title = {Non-Local Propagation of Correlations in Quantum Systems with Long-Range Interactions},
  author = {Richerme, Philip and Gong, Zhe-Xuan and Lee, Aaron and Senko, Crystal and Smith, Jacob and {Foss-Feig}, Michael and Michalakis, Spyridon and Gorshkov, Alexey V. and Monroe, Christopher},
  year = 2014,
  month = jul,
  journal = {Nature},
  volume = {511},
  number = {7508},
  pages = {198--201},
  issn = {0028-0836, 1476-4687},
  doi = {10.1038/nature13450},
  urldate = {2025-05-09},
  langid = {english}
}

@article{shi2018variational,
  title = {Variational Study of Fermionic and Bosonic Systems with Non-{{Gaussian}} States: {{Theory}} and Applications},
  shorttitle = {Variational Study of Fermionic and Bosonic Systems with Non-{{Gaussian}} States},
  author = {Shi, Tao and Demler, Eugene and Ignacio Cirac, J.},
  year = 2018,
  month = mar,
  journal = {Annals of Physics},
  volume = {390},
  pages = {245--302},
  issn = {00034916},
  doi = {10.1016/j.aop.2017.11.014},
  urldate = {2024-07-04},
  langid = {english}
}

@article{shi2020variational,
  title = {Variational {{Approach}} for {{Many-Body Systems}} at {{Finite Temperature}}},
  author = {Shi, Tao and Demler, Eugene and Cirac, J. Ignacio},
  year = 2020,
  month = oct,
  journal = {Physical Review Letters},
  volume = {125},
  number = {18},
  pages = {180602},
  issn = {0031-9007, 1079-7114},
  doi = {10.1103/PhysRevLett.125.180602},
  urldate = {2024-07-04},
  langid = {english}
}

@article{so2024trappedion,
  title = {Trapped-Ion Quantum Simulation of Electron Transfer Models with Tunable Dissipation},
  author = {So, Visal and Duraisamy Suganthi, Midhuna and Menon, Abhishek and Zhu, Mingjian and Zhuravel, Roman and Pu, Han and Wolynes, Peter G. and Onuchic, Jos{\'e} N. and Pagano, Guido},
  year = 2024,
  month = dec,
  journal = {Science Advances},
  volume = {10},
  number = {51},
  pages = {eads8011},
  issn = {2375-2548},
  doi = {10.1126/sciadv.ads8011},
  urldate = {2026-10-19},
  langid = {english}
}

@article{so2025quantum,
  title = {Quantum Simulation of Charge and Exciton Transfer in Multi-Mode Models Using Engineered Reservoirs},
  author = {So, Visal and Duraisamy Suganthi, Midhuna and Zhu, Mingjian and Menon, Abhishek and Tomaras, George and Zhuravel, Roman and Pu, Han and Wolynes, Peter G. and Onuchic, Jos{\'e} N. and Pagano, Guido},
  year = 2025,
  month = dec,
  journal = {Nature Communications},
  volume = {17},
  number = {1},
  pages = {438},
  issn = {2041-1723},
  doi = {10.1038/s41467-025-67116-6},
  urldate = {2026-10-19},
  langid = {english}
}

@article{sous2021phononinduced,
  title = {Phonon-Induced Disorder in Dynamics of Optically Pumped Metals from Nonlinear Electron-Phonon Coupling},
  author = {Sous, John and Kloss, Benedikt and Kennes, Dante M. and Reichman, David R. and Millis, Andrew J.},
  year = 2021,
  month = oct,
  journal = {Nature Communications},
  volume = {12},
  number = {1},
  pages = {5803},
  issn = {2041-1723},
  doi = {10.1038/s41467-021-26030-3},
  urldate = {2025-04-24},
  langid = {english}
}

@article{stojanovic2012quantum,
  title = {Quantum {{Simulation}} of {{Small-Polaron Formation}} with {{Trapped Ions}}},
  author = {Stojanovi{\'c}, Vladimir M. and Shi, Tao and Bruder, C. and Cirac, J. Ignacio},
  year = 2012,
  month = dec,
  journal = {Physical Review Letters},
  volume = {109},
  number = {25},
  pages = {250501},
  issn = {0031-9007, 1079-7114},
  doi = {10.1103/PhysRevLett.109.250501},
  urldate = {2025-05-09},
  copyright = {http://link.aps.org/licenses/aps-default-license},
  langid = {english}
}

@article{stolpp2020chargedensitywave,
  title = {Charge-Density-Wave Melting in the One-Dimensional {{Holstein}} Model},
  author = {Stolpp, Jan and Herbrych, Jacek and Dorfner, Florian and Dagotto, Elbio and {Heidrich-Meisner}, Fabian},
  year = 2020,
  month = jan,
  journal = {Physical Review B},
  volume = {101},
  number = {3},
  pages = {035134},
  issn = {2469-9950, 2469-9969},
  doi = {10.1103/PhysRevB.101.035134},
  urldate = {2024-07-05},
  langid = {english}
}

@article{wang2020zerotemperature,
  title = {Zero-Temperature Phases of the Two-Dimensional {{Hubbard-Holstein}} Model: {{A}} Non-{{Gaussian}} Exact Diagonalization Study},
  shorttitle = {Zero-Temperature Phases of the Two-Dimensional {{Hubbard-Holstein}} Model},
  author = {Wang, Yao and Esterlis, Ilya and Shi, Tao and Cirac, J. Ignacio and Demler, Eugene},
  year = 2020,
  month = nov,
  journal = {Physical Review Research},
  volume = {2},
  number = {4},
  pages = {043258},
  issn = {2643-1564},
  doi = {10.1103/PhysRevResearch.2.043258},
  urldate = {2026-11-04},
  langid = {english}
}

@article{white1992density,
  title = {Density Matrix Formulation for Quantum Renormalization Groups},
  author = {White, Steven R.},
  year = 1992,
  month = nov,
  journal = {Physical Review Letters},
  volume = {69},
  number = {19},
  pages = {2863--2866},
  issn = {0031-9007},
  doi = {10.1103/PhysRevLett.69.2863},
  urldate = {2024-07-05},
  copyright = {http://link.aps.org/licenses/aps-default-license},
  langid = {english}
}

@article{zhang2017observation,
  title = {Observation of a Many-Body Dynamical Phase Transition with a 53-Qubit Quantum Simulator},
  author = {Zhang, J. and Pagano, G. and Hess, P. W. and Kyprianidis, A. and Becker, P. and Kaplan, H. and Gorshkov, A. V. and Gong, Z.-X. and Monroe, C.},
  year = 2017,
  month = nov,
  journal = {Nature},
  volume = {551},
  number = {7682},
  pages = {601--604},
  issn = {0028-0836, 1476-4687},
  doi = {10.1038/nature24654},
  urldate = {2025-05-09},
  langid = {english}
}

@article{zhang2023soliton,
  title = {Soliton States from Quadratic Electron-Phonon Interaction},
  author = {Zhang, Zhongjin and Kuklov, Anatoly and Prokof'ev, Nikolay and Svistunov, Boris},
  year = 2023,
  month = dec,
  journal = {Physical Review B},
  volume = {108},
  number = {24},
  pages = {245127},
  issn = {2469-9950, 2469-9969},
  doi = {10.1103/PhysRevB.108.245127},
  urldate = {2025-06-12},
  langid = {english}
}

\startsupplement

\begin{widetext}

\begin{center}
{\bf {Supplemental Materials}}
\end{center}

\appendix

\section{Two-site model} \label{appendix: two-site models}

In this section, we analyze the two-site model with either quadratic or linear Holstein interactions, setting $J=0$ and $\omega_z=1$ (our energy unit) throughout.

We first consider the quadratic Holstein model defined in Eq.~\eqref{eq:full-model} for a two-site chain.
With $J=0$, the model becomes exactly solvable since the local fermion number $\hat{n}_i$ is conserved. 
The Hamiltonian therefore decomposes into independent bosonic sectors labeled by fixed occupations $n_i \in \{0,1\}$, within which the problem reduces to a quadratic bosonic Hamiltonian that can be diagonalized exactly.
 For fixed occupations $n_i=\langle\hat{n}_i\rangle\in \{0,1\}$ ($i=1,2$), the ground-state energy is given by
\begin{equation}
    E(n_1,n_2)=\frac{1}{2}\left[\sqrt{\lambda_1(n_1,n_2)}+\sqrt{\lambda_2(n_1,n_2)}\right],
\end{equation}
where $\lambda_{1,2}(n_1,n_2)$ are the eigenvalues of the effective stiffness matrix 
\begin{equation}
K_{\rm eff}=
\begin{pmatrix}
 1+\beta +4 g_2 n_1 & -\beta  \\
 -\beta  & 1+\beta +4 g_2 n_2 \\
\end{pmatrix}.
\end{equation}
which follows from the quadratic phonon Hamiltonian in Eq.~\eqref{eq:full-model}.
The ground-state energy is given by the sum of zero-point energies of the corresponding normal modes.

The explicit energies depend only on the total fermion number $N_{\rm tot}=n_1+n_2$, corresponding to $N_{\rm tot}=0,1,2$, respectively:
\begin{align}
    E_{0}=&\frac{1}{2} +\frac{1}{2}  \sqrt{1 + 2\beta}, \notag \\
    E_{1}=&\frac{1}{2}\sqrt{1  +\beta + 2 g_2 -\sqrt{ \beta ^2+4 g_2^2}} \notag \\
                       & + \frac{1}{2}\sqrt{1 + \beta + 2 g_2  +\sqrt{\beta ^2+4 g_2^2}}, \notag\\
    E_{2} =& \frac{1}{2} \sqrt{1+ 4 g_2} + \frac{1}{2} \sqrt{1  + 2\beta + 4 g_2}.
\end{align}

The effective coupling strength is defined via the binding energy,
\begin{equation}
    U_{\rm eff}=E_2+E_0-2E_1,
\end{equation}
which is always non-positive, reflecting an effective phonon-mediated attractive interaction between fermions. In the limit $g_2/\beta\rightarrow\infty$, $U_{\rm eff}$ converges to $ \frac{1}{2} + \frac{1}{2}\sqrt{1+2\beta}-\sqrt{1+\beta}$.
This saturation originates from the stiffening of the phonon modes at strong coupling.
The quadratic interaction enhances the effective phonon stiffness, leading to higher normal-mode frequencies 
and suppressing lattice fluctuations. Consequently, fermions become less effective at lowering their energy 
via phonon-mediated distortions, resulting in a saturation of the induced attractive interaction.

Next, we consider the linear Holstein interaction,
\begin{equation}
    \hat{H}^{\rm lin}_{\rm int}= 2 g_1 \sum _i \hat{r}_i \hat{n}_i.
\end{equation}
For fixed occupations, the solvable Hamiltonian $\hat{H}=\hat{H}_{\rm ph} + \hat{H}^{\rm lin}_{\rm int}$ has ground-state energy
\begin{equation} \label{eq: energy for linear model}
    E^{\rm lin}(n_1,n_2)=\frac{1}{2}\sum_{i,j=1}^{2} K^{-1}_{i j} n_i n_j,
\end{equation}
which is obtained by shifting the phonon coordinates and integrating out the quadratic bosonic degrees of freedom.
Here 
\begin{equation}
    K^{-1}=\frac{1}{1+2\beta}\begin{pmatrix}
 1+\beta  & \beta  \\
 \beta  & 1+\beta \\
\end{pmatrix}
\end{equation}
is the inverse of the two-site $K$ matrix defined in Eq.~\eqref{eq: K matrix}. 
From Eq.~\eqref{eq: energy for linear model}, the effective interaction can be written as $\hat{H}^{\rm lin}_{\rm eff} = U_{\rm eff}' \hat{n}_1 \hat{n}_2$, with $U_{\rm eff}'=-\frac{\beta}{1+2\beta}g_1^2$. 

In the strong-coupling regime, $U_{\rm eff}$ and $U_{\rm eff}'$ exhibit qualitatively different asymptotic behavior.
The quadratic Holstein model yields an interaction strength that saturates, whereas the linear model remains sensitive to the coupling strength.
In the quadratic model, the coupling enhances the phonon stiffness, increasing the phonon frequencies and suppressing lattice fluctuations.
Since the effective interaction is mediated by these fluctuations, their suppression limits further energy gain and leads to saturation. 
In contrast, the linear model does not modify the phonon stiffness, allowing the induced interaction to grow without bound as the coupling increases.

\section{NGS variational approach}
\label{appendix: NGS method}

In this section, we describe the NGS ansatz introduced in Eq.~\eqref{eq: NGS ansatz}, derive its variational energy, and present the imaginary-time equations used to optimize the state. The ansatz correlates the bosonic and fermionic degrees of freedom through a density-dependent squeezing transformation,
\begin{equation}
|\Psi_{\mathrm{NGS}}\rangle
=U_S|\Psi_{\rm GS}\rangle,
\qquad
U_S=\exp\!\left[-\frac{i}{4}\sum_{ij}\lambda_{ij}Q_i n_j\right],
\qquad
|\Psi_{\rm GS}\rangle=|G_b\rangle\otimes|G_f\rangle,
\label{eq:ngs-ansatz}
\end{equation}
where $Q_i=\{\bar{x}_i,\bar{p}_i\}$, $n_j=c_j^\dagger c_j$, and $\lambda_{ij}$ are real variational parameters. The reference states $|G_b\rangle$ and $|G_f\rangle$ are pure Gaussian states. We set the bosonic displacement to zero to preserve the $\mathbb{Z}_2$ symmetry $(\bar{x},\bar{p})\mapsto(-\bar{x},-\bar{p})$.
For analytical convenience, we use the rescaled variables $\bar{x}_i=\sqrt{2}x_i$, $\bar{p}_i=\sqrt{2}p_i$, and $\bar{g}_2=2g_2$. The bosonic quadratures are then
$\bar{x}_i=b_i+b_i^\dagger$ and
$\bar{p}_i=i(b_i^\dagger-b_i)$, with
$[\bar{x}_i,\bar{p}_j]=2i\delta_{ij}$.
In this convention, an uncoupled oscillator satisfies
$(\bar{p}_i^2+\bar{x}_i^2)/4=b_i^\dagger b_i+1/2$,
and the bosonic vacuum has covariance matrix $\Gamma_R=I_{2N}$.

For a system of $N$ sites, we collect the quadratures and Majorana operators into
$R=(\bar{x}_1,\ldots,\bar{x}_N,\bar{p}_1,\ldots,\bar{p}_N)^T$
and $m=(c+c^\dagger,i(c^\dagger-c))^T$, respectively.
Their covariance matrices are defined by
$(\Gamma_R)_{ab}=\langle\{R_a,R_b\}\rangle_b/2$
and
$(\Gamma_m)_{ab}=i\langle[m_a,m_b]\rangle_f/2$,
where $\langle\cdot\rangle_b$ and $\langle\cdot\rangle_f$ denote expectation values in the corresponding Gaussian reference states.
We also introduce $Y_b=\sigma^y\otimes I_N$ and $\sigma_f=iY_b$, with $\sigma^y$ the Pauli matrix. The two-point functions are therefore
$\langle RR^T\rangle_b=\Gamma_R-Y_b$
and
$\langle mm^T\rangle_f=I-i\Gamma_m$.

\subsection{Energy}

In the quadrature convention defined above, the Hamiltonian can be recast into
\begin{equation}
H=\sum_{i<j}\left[\bar{J}_{ij}P_{ij}c_i^\dagger c_j+\mathrm{H.c.}\right]
+\frac14\sum_i\bar{p}_i^2
+\frac14\sum_{ij}K_{ij}\bar{x}_i\bar{x}_j
+\bar{g}_2\sum_i n_i\bar{x}_i^2,
\label{eq:ngs-hamiltonian}
\end{equation}
where $\bar{J}_{ij}=4J/|i-j|^3$. The Jordan--Wigner string is
$P_{ij}=\exp(i\sum_\ell\alpha_\ell^{ij}n_\ell)$,
where $\alpha_\ell^{ij}=\pi$ for $i<\ell<j$ and is zero otherwise; thus, the string excludes both endpoints.
The density-dependent squeezing transformation rescales the quadratures according to
$U_S^\dagger\bar{x}_iU_S=e^{\sum_k\lambda_{ik}n_k}\bar{x}_i$
and
$U_S^\dagger\bar{p}_iU_S=e^{-\sum_k\lambda_{ik}n_k}\bar{p}_i$.
Defining the transformed Hamiltonian $H_S=U_S^\dagger HU_S$, we evaluate the variational energy as
$E=\langle\Psi_{\rm GS}|H_S|\Psi_{\rm GS}\rangle$.
Because the reference state is a product of bosonic and fermionic Gaussian states, the expectation values factorize, giving
\begin{equation}
\begin{aligned}
E={}&2\operatorname{Re}\sum_{i<j}\bar{J}_{ij}\mathcal P_{ij}\mathcal T_{ij}
+\frac14\sum_i(\Gamma_{\bar{p}\bar{p}})_{ii}\omega_-^{ii}
\\
&+\frac14\sum_{ij}K_{ij}(\Gamma_{\bar{x}\bar{x}})_{ij}\omega_+^{ij}
+\bar{g}_2\sum_j(\Gamma_{\bar{x}\bar{x}})_{jj}\nu_j.
\end{aligned}
\label{eq:ngs-energy}
\end{equation}
Here $\Gamma_{\bar{x}\bar{x}}$ and $\Gamma_{\bar{p}\bar{p}}$ are the corresponding blocks of $\Gamma_R$.
The hopping contribution contains the fermionic correlator
$\mathcal P_{ij}=\langle P_{ij}c_i^\dagger c_j\rangle_f$
and the bosonic overlap
$\mathcal T_{ij}=\langle e^{-i\sum_k(\lambda_{kj}-\lambda_{ki})Q_k/4}\rangle_b$.
The latter can be written as
\begin{equation}
\mathcal T_{ij}
=\left[\det\left(
\frac{S^{ij}+I}{2}
+\frac{S^{ij}-I}{2}\Gamma_RY_b
\right)\right]^{-1/2},
\qquad
S^{ij}=\operatorname{diag}\!\left(e^{\theta^{ij}},e^{-\theta^{ij}}\right),
\label{eq:ngs-bosonic-overlap}
\end{equation}
where $\theta^{ij}_{k}=(\lambda_{kj}-\lambda_{ki})$.
The square-root branch is chosen continuously from
$\mathcal T_{ij}=1$ at $\lambda=0$.
The fermionic factors in Eq.~\eqref{eq:ngs-energy} are obtained from the generating function
$Z_f(\boldsymbol a)=\langle e^{\sum_k a_kn_k}\rangle_f$.
Introducing
$A=I_2\otimes\operatorname{diag}(\boldsymbol a)$
and $L=(I-e^A)^{1/2}$, we have
\begin{equation}
Z_f(\boldsymbol a)
=s_N\operatorname{Pf}\!\left[\frac{\Gamma_F(\boldsymbol a)}2\right],
\qquad
\Gamma_F(\boldsymbol a)
=L\Gamma_mL-(I+e^A)\sigma_f.
\label{eq:ngs-counting-function}
\end{equation}
For the Majorana ordering specified above,
$s_N=(-1)^{N(N+1)/2}$, which ensures
$Z_f(\boldsymbol 0)=1$.
For real $\boldsymbol a$, the generating function satisfies
$Z_f(\boldsymbol a)>0$.
To express the hopping correlator, define
$v_i=(\boldsymbol e_i^T,-i\boldsymbol e_i^T)^T$,
where $\boldsymbol e_j$ is the $j$th unit vector, together with
$\mathcal R(\boldsymbol a)
=[I+(I-e^A)(\sigma_f\Gamma_m-I)/2]^{-1}$.
Then
\begin{equation}
\mathcal P_{ij}
=\frac{i}{4}Z_f(i\boldsymbol\alpha^{ij})
v_j^\dagger(\Gamma_m+\sigma_f)
\mathcal R(i\boldsymbol\alpha^{ij})v_i.
\label{eq:ngs-hopping-correlator}
\end{equation}
The oscillator and interaction terms involve
\begin{equation}
\omega_\pm^{ij}
=Z_f(\boldsymbol a_\pm^{ij}),
\qquad
(a_\pm^{ij})_k=\pm(\lambda_{ik}+\lambda_{jk}),
\qquad
\nu_j=
\left.\frac{\partial Z_f(\boldsymbol a)}{\partial a_j}
\right|_{a_k=2\lambda_{jk}}.
\label{eq:ngs-oscillator-averages}
\end{equation}
In particular,
$\nu_j=\langle n_j e^{2\sum_k\lambda_{jk}n_k}\rangle_f$.
At $\lambda=0$, these expressions reduce to
$\mathcal T_{ij}=\omega_\pm^{ij}=1$
and $\nu_j=\langle n_j\rangle_f$.

\subsection{Imaginary-time evolution to find the ground state}

Following Ref.~\cite{shi2018variational}, we obtain the variational ground state by projecting the normalized imaginary-time equation
$\partial_\tau|\Psi\rangle=-(H-E)|\Psi\rangle$
onto the tangent space of the NGS ansatz.
We first determine $\dot\lambda$ from the highest-order, non-Gaussian tangent component. Once $\dot\lambda$ is known, projection onto the remaining Gaussian components determines the evolution of the covariance matrices.

The variation of $U_S$ generates terms proportional to $Q_i n_j$. These contain a non-Gaussian component, Gaussian components, and an overall phase, as seen from the decomposition
\begin{equation}
Q_i n_j
=\delta Q_i\delta n_j
+\langle n_j\rangle_f\delta Q_i
+\langle Q_i\rangle_b\delta n_j
+\langle Q_i\rangle_b\langle n_j\rangle_f,
\end{equation}
where
$\delta Q_i=Q_i-\langle Q_i\rangle_b$
and
$\delta n_j=n_j-\langle n_j\rangle_f$.
The first term is the highest-order component and cannot be generated by varying the Gaussian reference states alone. In the transformed frame, its associated tangent is
\begin{equation}
|\psi_{ij}\rangle
=-\frac{i}{4}\delta Q_i\delta n_j|\Psi_{\rm GS}\rangle.
\end{equation}
Projection onto these tangents gives the equation for the non-Gaussian parameters,
\begin{equation}
\dot\lambda
=-(\mathcal D^R)^+\chi
\big[(\mathcal D^C)^+\big]^T,
\label{eq:ngs-lambda-evolution}
\end{equation}
where a dot denotes $\partial_\tau$.
The matrices entering this equation are defined by
\begin{equation}
\begin{aligned}
\chi_{ij}
&=\operatorname{Re}
\langle\psi_{ij}|(H_S-E)|\Psi_{\rm GS}\rangle,
\\
\mathcal D^R_{ik}
&=\frac1{16}\langle\delta Q_i\delta Q_k\rangle_b,
\qquad
\mathcal D^C_{jl}
=\langle\delta n_j\delta n_l\rangle_f.
\end{aligned}
\label{eq:ngs-force-and-metric}
\end{equation}
The superscript $+$ denotes the Moore--Penrose pseudoinverse, which removes redundant directions when the metric is singular. 

Having determined $\dot\lambda$, we account for the Gaussian components generated by the same transformation $U_S$. Their contributions enter the covariance equations through the connection matrices
\begin{equation}
O_R=-i\begin{pmatrix}0&A_R\\A_R&0\end{pmatrix},
\qquad
O_C=-\frac{i}{2}\begin{pmatrix}A_C&0\\0&-A_C\end{pmatrix},
\label{eq:ngs-connection-matrices}
\end{equation}
where $A_R$ and $A_C$ are diagonal, with
\begin{equation}
(A_R)_{ii}=\sum_j\dot\lambda_{ij}\langle n_j\rangle_f,
\qquad
(A_C)_{jj}=\frac12\sum_i\langle Q_i\rangle_b\dot\lambda_{ij}.
\end{equation}
Thus, at a given variational state, both connection matrices are fixed by $\dot\lambda$. For a time-reversal-invariant bosonic reference state,
$\langle Q_i\rangle_b=0$ and hence $O_C=0$, while $O_R$ generally remains nonzero.

To express the Gaussian evolution, we use the Nambu vector
$C=(c,c^\dagger)^T$
and its covariance matrix
$\Gamma_C=\langle CC^\dagger\rangle_f$.
The Nambu and Majorana representations are related by
$m=WC$, where
$W=\left(\begin{smallmatrix}I&I\\-iI&iI\end{smallmatrix}\right)$.
The quadratic terms governing the Gaussian evolution are characterized by the effective matrices
\begin{equation}
\mathcal H_R=4\frac{\partial E}{\partial\Gamma_R},
\qquad
\mathcal H_C
=2iW^\dagger\frac{\partial E}{\partial\Gamma_m}W.
\label{eq:ngs-effective-energy-matrices}
\end{equation}
The bosonic and Majorana gradients are taken in the spaces of real symmetric and real antisymmetric matrices, respectively.
Projection onto the Gaussian tangent components then gives
\begin{equation}
\begin{aligned}
\dot\Gamma_R
&=Y_b\mathcal H_RY_b
-\Gamma_R\mathcal H_R\Gamma_R
+i(\Gamma_RO_R\sigma_f-\sigma_fO_R\Gamma_R),
\\
\dot\Gamma_C
&=\{\Gamma_C,\mathcal H_C\}
-2\Gamma_C\mathcal H_C\Gamma_C
+[\Gamma_C,O_C].
\end{aligned}
\label{eq:ngs-covariance-evolution}
\end{equation}
At each imaginary-time step, we first evaluate $\dot\lambda$, which fixes the connection matrices $O_R$ and $O_C$, and then determine $\dot\Gamma_R$ and $\dot\Gamma_C$.
In continuous time, the projected flow satisfies
$\dot E=-2\|\dot\Psi\|^2\leq0$
in the parallel-transport phase convention and preserves the purity constraints
$\Gamma_RY_b\Gamma_R=Y_b$
and $\Gamma_C^2=\Gamma_C$.
Among the converged states obtained from the initial states considered, we select the one with the lowest energy as the variational ground-state estimate.

\section{Extra data for the first-order phase transitions} \label{appendix: first-order phase transitions}
\begin{figure}
    \centering
    \includegraphics[width=0.35\linewidth]{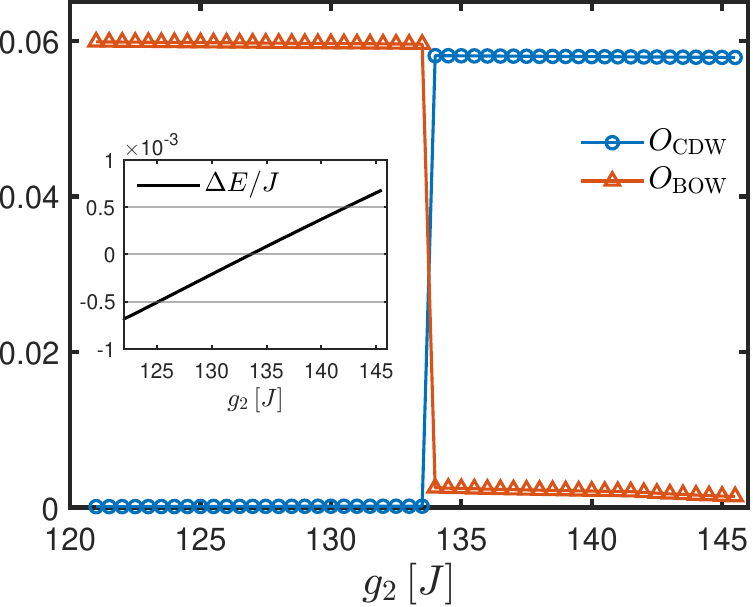}
    \hspace{0.25cm}
    \includegraphics[width=0.36\linewidth]{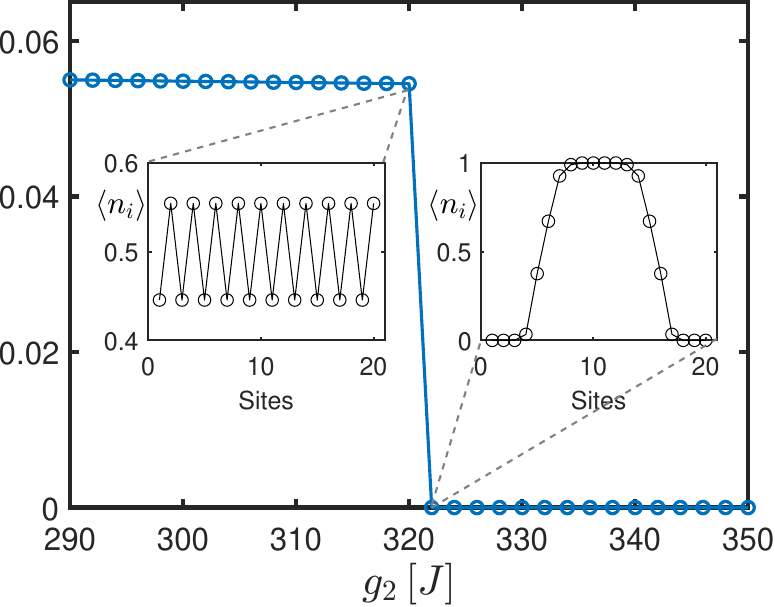}
    \caption{First-order phase transitions along the dashed line in Fig.~\ref{fig: phase diagram}(a). Left: Order parameters $O_{\rm BOW}$ and $O_{\rm CDW}$ across the BOW–CDW boundary. The inset shows the energy difference $\Delta E = E_{\rm CDW} - E_{\rm BOW}$. Right: $O_{\rm CDW}$ across the CDW–PS boundary. The insets display the fermion density profiles of the CDW and PS states near the boundary.  }
    \label{fig: first-order phase transitions}
\end{figure}

We investigate the phase transitions along the dashed line in Fig.~\ref{fig: phase diagram}(a) and find that both the BOW–CDW and CDW–PS transitions are of first order.

The left panel of Fig.~\ref{fig: first-order phase transitions} shows the ground-state order parameters $O_{\rm BOW}$ and $O_{\rm CDW}$ as functions of $g_{2}$.
The BOW–CDW transition occurs at $g_{\rm BOW\text{-}CDW} \simeq 138 J$, where both order parameters change discontinuously. 
For $g_{2}<g_{\rm BOW\text{-}CDW}$, $O_{\rm BOW}$ is finite while $O_{\rm CDW}$ vanishes, characterizing the BOW phase.
Conversely, for $g_{2}>g_{\rm BOW\text{-}CDW}$, $O_{\rm CDW}$ becomes finite and $O_{\rm BOW}$ vanishes, identifying the CDW phase.
To probe the energy landscape, we employed representative BOW and CDW ground states as initial states for the NGS approach.
The inset displays the energy difference $\Delta E = E_{\rm CDW} - E_{\rm BOW}$, which increases monotonically with $g_{2}$ and crosses zero at the phase boundary.

The right panel of Fig.~\ref{fig: first-order phase transitions} shows the behavior of $O_{\rm CDW}$ near the CDW–PS boundary.
At $g_{\rm CDW\text{-}PS} \simeq 321$, $O_{\rm CDW}$ abruptly drops from a finite value to zero, signaling the first-order transition.
The inset panels show the fermion density profile of the two states that are closest to the phase boundary.
The inset panels compare the fermion density profiles of the two competing states closest to the boundary: the CDW state (left) exhibits periodic oscillations, while the PS state (right) shows a compact region of fully occupied sites.
The sharp contrast in density profiles across the boundary provides further evidence that the CDW–PS transition is first order.

Furthermore, the results demonstrate that the NGS approach can capture various competing phases. In addition, metastable superconducting states can be obtained by utilizing initial states that break the $U(1)$ symmetry (see Appendix \ref{appendix: metastable BCS state}).

\section{Benchmark with DMRG} \label{appendix:dmrg-comparison}

We compare our numerical results obtained with the non-Gaussian variational ansatz, as detailed in \ref{appendix: NGS method}, with results from density-matrix renormalization group (DMRG) calculations~\cite{white1992density}.
DMRG calculations were performed using the TeNPy Library (version 1.0.6)~\cite{hauschild2024tensor}.

As a case study, we choose open boundary conditions for a system size $L = 20$ and compare the two numerical methods in the BOW and CDW regimes of the model from Eq.~\eqref{eq:full-model}.
From the numerically calculated approximations to the ground state, $|\Psi_\mathrm{NGS}\rangle$ and $|\Psi_\mathrm{DMRG}\rangle$, we calculate the ground-state energy $E_g = \langle \hat H\rangle$, the local fermion density $\langle \hat n_i \rangle$, the local phonon number at each site and the electron-phonon correlation $\Pi_{ii}$.
The comparison between those results is shown in Fig.~\ref{fig:benchmark}, for different values of the coupling strength $g_2$, $\omega_z = 1$ and $\beta = 1$.
In Fig.~\ref{fig:benchmark}(a), the ground-state energies are shown for $g_2=0.2, 0.4, ..., 2$.
In the remaining panels, Fig.~\ref{fig:benchmark}(b-d), results are shown for three selected values of the coupling strength, $g_2 = 0.2, 1.0, 2.0$.

We find good agreement between both methods across the scanned parameter regimes for all observables considered.
The ground-state energy, the fermion number, and the phonon number agree quantitatively well.
The electron-phonon correlations, measured by $\Pi_{ii}$, that we find with both methods, agree qualitatively.
However, here we see differences that are more pronounced at a larger coupling strength $g_2$ and at the edges of the system, which shows that these may be attributed to a finite-size effect.

\begin{figure}
    \centering
    \includegraphics[width=0.6\linewidth]{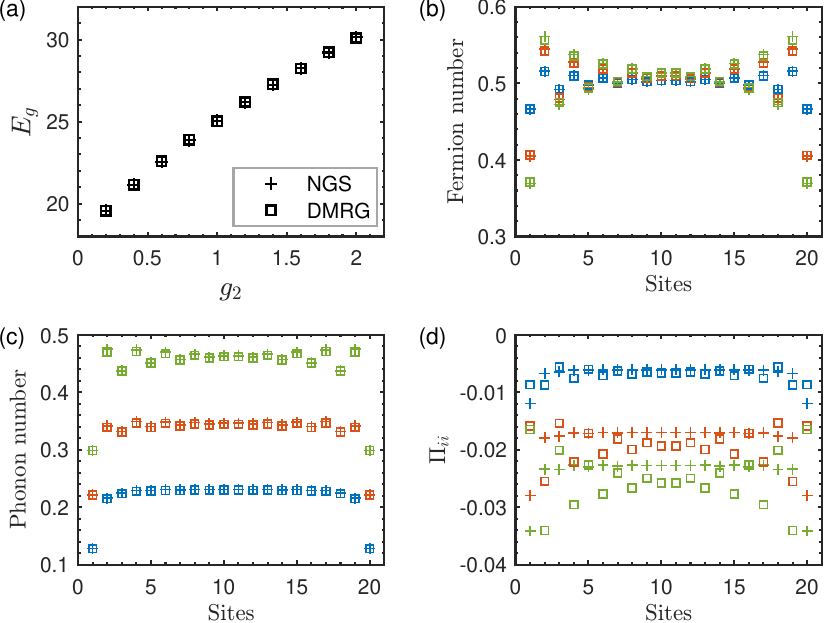}
    \caption{Benchmark between NGS and DMRG results. (a) Ground-state energy as a function of $g_2$. Profiles of (b) fermion number, (c) phonon number, and on-site electron-phonon correlation $\Pi_{ii}$, for $g_2=0.2$  (blue marks), $g_2=1.0$ (red marks), and $g_2=2.0$ (green marks).  Parameter used are $J=0.1,\omega_z=1,\beta=1,L=20.$}
    \label{fig:benchmark}
\end{figure}

\section{Metastable superconducting states at different fillings}
\label{appendix: metastable BCS state}

Superconducting (SC) states have been reported in the linear spin-Holstein model \cite{knorzer2022spinholstein}.
This motivates us to investigate SC states in the quadratic Holstein model in the presence of competing orders.
Using the NGS approach, we initialize the system in product states of uniform fermionic BCS states and the bosonic zero-phonon state, allowing for broken $U(1)$ symmetry.
Within the uniform variational manifold, we obtain a paired NGS branch, which we refer to as the SC branch.

To quantify the energetic competition, we compare the SC branch with the variational ground state for fillings $\nu=0.3,0.4,\ldots,0.7$ at the phonon frequency marked by the dashed line in Fig.~\ref{fig: phase diagram}(a) of the main text.
Figure~\ref{fig: metastable BCS state} presents the energy difference $(e_{\mathrm{SC}}-e_g)/J$, where $e_{\mathrm{SC}}=E_{\mathrm{SC}}/L$ and $e_g=E_g/L$ are the corresponding energies per site.
Away from half filling, the variational ground states are mixed BOW/CDW states (shown by the filled markers), except at strong coupling for $\nu=0.3$, where a PS state is favored (shown by open markers).
At half filling, the ground state is either a BOW or a CDW state [see Fig.~\ref{fig: phase diagram}(a)].
The positive energy differences indicate that the SC branch lies above these competing ground states in energy.
Nevertheless, by applying weak translation-symmetry-breaking perturbations, we find that states on the SC branch are metastable against these perturbations at the sampled parameter points.

The energy difference exhibits distinct filling-dependent trends.
At $\nu=0.4$ and $0.6$, the energy differences are close and decrease gradually with increasing coupling.
The half-filled branch exhibits a similar decrease but has a larger energy difference.
By contrast, the energy difference at $\nu=0.7$ is nearly independent of coupling.
At $\nu=0.3$, the energy difference initially increases slowly and then rises rapidly at the sampled couplings $g_2/J\geq160$, as shown in the inset.
In this regime, the variational ground state exhibits pronounced spatial segregation into dense and dilute regions, and the growing energetic advantage of this PS state over the SC branch accounts for the rapid increase.

\begin{figure}[t]
\centering
\includegraphics[width=0.45\linewidth]{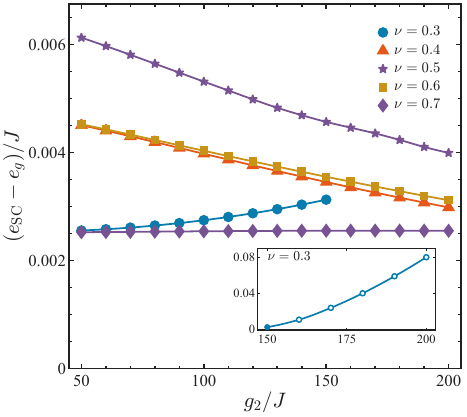}
\caption{Energy difference per site between the uniform SC branch and the variational ground state, $(e_{\mathrm{SC}}-e_g)/J$, for different fillings $\nu$.
Open markers denote PS ground states; filled markers denote mixed CDW/BOW ground states away from half filling.
At $\nu=0.5$, the ground state is either a BOW or a CDW state, as shown in Fig.~\ref{fig: phase diagram} of the main text.}
The inset shows the rapid increase in the energy difference at $\nu=0.3$ as the PS state becomes energetically favored over the mixed CDW/BOW state.
Parameters are $L=20$, $\beta=1$, and $\omega_z/J=316$.
\label{fig: metastable BCS state}
\end{figure}

\end{widetext}

\end{document}